\documentclass[aps,prb,longbibliography,showpacs,twocolumn,superscriptaddress]{revtex4-2}

\usepackage[utf8]{inputenc}
\usepackage{amsmath,amsfonts,amssymb}
\usepackage{pifont}
\usepackage{rotating}
\usepackage{graphicx}
\graphicspath{{figures/}}
\usepackage{epstopdf}
\usepackage{color}
\usepackage[caption=false]{subfig}
\usepackage{soul}
\usepackage{booktabs}
\usepackage{multirow}
\definecolor{dark-red}{rgb}{0.9,0.15,0.15}
\definecolor{dark-blue}{rgb}{0.15,0.15,0.4}
\definecolor{medium-blue}{rgb}{0,0,0.5}

\usepackage{hyperref}
\hypersetup{
	colorlinks=true,
	citecolor=blue,
	linkcolor=blue,
	urlcolor=blue
}

\begin{document}
\raggedbottom
\title{Structural and Magnetic Properties of the Quasi-Two-Dimensional Cu-Based Square-Lattice Compound (CsCl)$_2$Cu(VO$_3$)$_2$}
\author{Monika Jawale}
\email{monikajawale12@gmail.com}
\affiliation{Department of Physics, Indian Institute of Technology Bombay, Mumbai 400076, India}
\author{C. Dhanasekhar}
\affiliation{Department of Physics, National Sun Yat-sen University, Kaohsiung 80424, Taiwan}
\author{Prashanta K. Mukharjee}
\affiliation{Experimental Physics VI, Center for Electronic Correlations and Magnetism, University of Augsburg, Augsburg 86159, Germany}
\author{N. Büttgen}
\affiliation{Experimental Physics V, Center for Electronic Correlations and Magnetism, University of Augsburg, Augsburg 86159, Germany}
\author{P. D. Babu}
\affiliation{UGC-DAE Consortium for Scientific Research, Mumbai Centre, BARC Campus, Mumbai 400085, India}
\author{M. C. Rahn}
\affiliation{Experimental Physics VI, Center for Electronic Correlations and Magnetism, University of Augsburg, Augsburg 86159, Germany}
\author{Jörg Sichelschmidt}
\affiliation{Max Planck Institute for Chemical Physics of Solids, 01187 Dresden, Germany}
\author{Kirill Vasin}
\affiliation{Experimental Physics V, Center for Electronic Correlations and Magnetism, University of Augsburg, Augsburg 86159, Germany}
\author{Sagar Mahapatra}
\affiliation{Department of Physics, Indian Institute of Science Education and Research, Pune 411008, India}
\author{Nashra Pistawala}
\affiliation{Department of Physics, Indian Institute of Science Education and Research, Pune 411008, India}
\author{S. Erdmann}
\affiliation{Experimental Physics VI, Center for Electronic Correlations and Magnetism, University of Augsburg, Augsburg 86159, Germany}
\author{C. Ritter}
\affiliation{Institut Laue-Langevin, 71 Avenue des Martyrs, BP 156, F-38042 Grenoble, Cedex 9, France}
\author{Alex Louat}
\affiliation{ISIS Pulsed Neutron and Muon Source, STFC Rutherford Appleton Lab, Harwell Campus, Didcot OX11 0QX, Oxon, England}
\author{P. Gegenwart}
\affiliation{Experimental Physics VI, Center for Electronic Correlations and Magnetism, University of Augsburg, Augsburg 86159, Germany}
\author{H. D. Yang}
\affiliation{Department of Physics, National Sun Yat-sen University, Kaohsiung 80424, Taiwan}
\author{István Kézsmárki}
\affiliation{Experimental Physics V, Center for Electronic Correlations and Magnetism, University of Augsburg, Augsburg 86159, Germany}
\author{A.V. Mahajan} 
\email{mahajan@phy.iitb.ac.in}
\affiliation{Department of Physics, Indian Institute of Technology Bombay, Mumbai 400076, India}

\begin{abstract}
Complementing the archetypal antiferromagnetism of cuprate superconductors, materials with ferromagnetic interactions on a Cu square net are relatively rare. Here, we investigate the salt-inclusion vanadate (CsCl)$_2$Cu(VO$_3$)$_2$ (CCCVO) to open up a realization of this less-common scenario of low-dimensional quantum magnetism to experimental study. We find a tetragonal-to-orthorhombic transition near $T_\mathrm{s}=146$\,K, which leads to the inequivalence of two quasi-square Cu networks, distorted by $\approx6$\,\%. Magnetometry confirms dominant ferromagnetic interactions, with a Curie–Weiss temperature of $\Theta_\mathrm{CW}\approx7.7$\,K. This is consistent with heat capacity, $^{133}$Cs nuclear magnetic resonance, and electron spin resonance measurements, and suggests that short-ranged in-plane ferromagnetic order and slow dynamics originate around $\approx 8$\,K. However, a long-ranged antiferromagnetic stacking, evidenced by muon spin-rotation and neutron powder diffraction, only sets in at $T_{\rm N1}\approx2.8$\,K and undergoes an order-order transition at $T_{\rm N2}\approx1.5$\,K. While the nature of this reordering remains elusive, below $T_\mathrm{N2}$, the Cu moments are ferromagnetically aligned within the quasi-square layers, with A-type stacking and an ordered moment of $0.82(1)\,\mu_{\rm B}$/Cu at 50~mK. Taken together, our results indicate a hierarchy of (anti-)ferromagnetic inter- and intra-layer correlations. The narrow intermediate antiferromagnetic phase further points to a subtle balance of competing interactions, possibly related to the inequivalence of neighboring Cu layers at low temperatures. This suggests an experimental opportunity to study the structural tunability of ferromagnetic $S=1/2$ square networks.

\end{abstract}
				
\date{\today}

\maketitle

\section{Introduction}
\label{intro}

Layered Cu$^{2+}$ ($3d^9$, $S=\frac{1}{2}$) square-lattice compounds provide an important platform for investigating low-dimensional quantum magnetism. The combination of reduced dimensionality and small spin  makes these systems sensitive to quantum fluctuations, structural distortions, and competing magnetic interactions~\cite{lacroix2011,manousakis1991,balents2010}. Their importance is particularly evident in cuprates, where the physics of CuO$_2$ square lattices has been central to the understanding of high-temperature superconductivity~\cite{Bednorz1986,keimer2015}. In most Cu-based square-lattice materials, magnetic interactions are predominantly antiferromagnetic, reflecting strong superexchange mediated by nearly linear Cu--ligand--Cu bonds. Within the Goodenough--Kanamori--Anderson framework, the overlap between half-filled Cu $d_{x^2-y^2}$ orbitals and ligand $p$ orbitals stabilizes robust antiferromagnetic exchange interactions \cite{Anderson1950,goodenough1958,kanamori1959}. Consequently, Cu square lattices are widely regarded as canonical realizations of the $S=\frac{1}{2}$ Heisenberg antiferromagnet, exemplified by La$_2$CuO$_4$ \cite{anderson1987}.

Unlike oxide-based cuprates, where strong Cu--O--Cu superexchange generally stabilizes antiferromagnetism, Cu-halide compounds can exhibit markedly different exchange behavior. Enhanced Cu--Cl covalency increases the ligand contribution to the magnetic orbital. This allows the ferromagnetic exchange arising from Hund's coupling on the Cl ligand to compete with and, in favorable geometries, overcome the conventional antiferromagnetic kinetic exchange \cite{lebernegg2013}. Consequently, experimentally realized Cu-based square-lattice systems with dominant ferromagnetic interactions remain comparatively rare. One representative example is the layered hybrid Cu-halide compound (3-FbaH)$_2$CuCl$_4$, which exhibits in-plane ferromagnetic order below approximately 7~K \cite{Han2022}.

In this work, we investigate the salt-inclusion vanadate (CsCl)$_2$Cu(VO$_3$)$_2$ (CCCVO). Its crystal structure consists of Cu-based layers separated by nonmagnetic VO$_4$ tetrahedra and Cs ions, resulting in a large interlayer separation and an enhanced two-dimensional character. The Cu$^{2+}$ ions are coordinated by both Cl and O ligands, forming distorted CuO$_2$Cl$_4$ octahedra that define a quasi-planar square-lattice arrangement. Although the synthesis and room-temperature powder x-ray diffraction pattern of CCCVO have previously been reported~\cite{queen2008}, its low-temperature structural evolution and magnetic properties have remained largely unexplored. 

Here, we present a comprehensive experimental investigation of CCCVO using synchrotron X-ray diffraction, magnetization, heat capacity, THz spectroscopy, $^{133}$Cs NMR, electron spin resonance (ESR), neutron powder diffraction (NPD), and $\mu$SR measurements. Synchrotron diffraction reveals a tetragonal-to-orthorhombic structural transition near 140~K, accompanied by a weak distortion of the Cu square lattice. CCCVO exhibits dominant ferromagnetic interactions, as evidenced by a positive Curie--Weiss temperature of $\theta_{\rm CW}\approx7.7$~K, consistent with the development of short-range ferromagnetic correlations below approximately 8~K. At $T_{\rm N1}\simeq2.8$~K, the ferromagnetic layers lock into an antiferromagnetic stacking, consistent with the onset of zero-field spontaneous muon-spin precession in this temperature range. However, the neutron powder diffraction intensities also confirm that this long-ranged three-dimensional order undergoes a reordering transition at $T_{\rm N2}\simeq1.5$~K.

The paper is organized as follows. In Section~\ref{exp}, we describe the synthesis of high-quality single crystals and summarize the experimental methods employed in this study. Section~\ref{res} presents the experimental results and analysis. We first discuss the temperature-dependent crystal structure and the tetragonal-to-orthorhombic transition revealed by synchrotron X-ray diffraction. We then examine the magnetic properties using magnetization and heat-capacity measurements, which establish the presence of dominant ferromagnetic interactions and pronounced short-range magnetic correlations. Local-probe investigations using $^{133}$Cs NMR and ESR to elucidate the evolution of short-range magnetic correlations. The low-temperature magnetic structure and spin dynamics are subsequently established through neutron powder diffraction and $\mu$SR measurements. In Sec.~\ref{discussion}, we discuss the implications of these results in the context of low-dimensional ferromagnetic correlations, weak interlayer coupling, and the emergence of field-sensitive long-range order in a Cu-based square-lattice system. Finally, Sec.~\ref{conclusion} summarizes the main conclusions of this work.

\section{Experimental Details}
\label{exp}

Single crystals of (CsCl)$_2$Cu(VO$_3$)$_2$ were synthesized by a solid-state reaction between CsCl and a pre-synthesized Cu(VO$_3$)$_2$ precursor. Polycrystalline Cu(VO$_3$)$_2$ was prepared from stoichiometric mixtures of CuO (Alfa Aesar, 99.995\%) and V$_2$O$_5$ (Alfa Aesar, 99.995\%), by repeated grinding and thermal treatment in air~\cite{Golubev2020}. The resulting precursor was mixed with stoichiometric CsCl (Alfa Aesar, 99.995\%), pressed into a pelletand sealed in an evacuated quartz ampoule at approximately ($\sim 10^{-2}$) mbar. The ampoule was placed horizontally in a box furnace, heated at 700$^\circ$C for 48 h, slowly cooled to 300$^\circ$C at 5$^\circ$C/h,  and subsequently furnace-cooled to room temperature. Green plate-like single crystals with typical lateral dimensions of 2--5 mm were mechanically separated from the reaction product.

Phase purity and crystal structure were examined by laboratory and synchrotron powder X-ray diffraction. Temperature-dependent synchrotron powder XRD measurements were performed between 100 and 400 K at the National Synchrotron Radiation Research Center, Taiwan, using a wavelength of $\lambda = 0.61992$~\AA. Rietveld refinements were performed using the \texttt{FullProf suite}. Laboratory powder XRD measurements were performed down to 12.5~K using a PANalytical diffractometer with Cu-K$\alpha$ radiation ($\lambda = 1.5406$~\AA). Single-crystal orientations were determined by Laue diffraction (Photonic Science, UK) equipped with a tungsten target in backscattering geometry and analyzed using the \textsc{OrientExpress} software package~\cite{Laughier1983}. The chemical composition was examined using energy-dispersive X-ray spectroscopy (EDS). Temperature-dependent THz transmission spectroscopy was performed using a TeraFlash spectrometer (Toptica).

Magnetization measurements were performed using a Quantum Design SQUID-VSM magnetometer in the temperature range 0.4--300~K, with magnetic fields up to 70~kOe, applied parallel and perpendicular to the crystallographic $c$ axis. Heat-capacity measurements performed using a Quantum Design PPMS (Dynacool) in the temperature range 2–-300~K, with additional measurements down to 0.4~K using a $^3$He insert.

$^{133}$Cs NMR measurements were performed on single crystal (mass $\approx$5\,mg; dimensions $5 \times 6 \times 0.18$\,mm$^3$), with the crystallographic $c$-axis aligned parallel to the applied magnetic field, using a coherent spin-echo pulse spectrometer. Field-swept spectra and spin-lattice relaxation rates ($1/T_1$) were measured as functions of temperature and magnetic field. ESR measurements were performed using a continuous-wave X-band spectrometer at a frequency of 9.4 GHz equipped with a helium-flow cryostat.

NPD measurements were carried out on the D20 diffractometer at the Institut Laue-Langevin (Grenoble, France) using a neutron wavelength of $\lambda = 2.42$\,\AA~\cite{jawale2025}. Powder samples with a total mass of approximately 1.2\,g were prepared by crushing several single crystals. Diffraction patterns were collected between 50\,mK and 4\,K using a dilution refrigerator insert. The NPD patterns were analysed using the \texttt{FullProf} suite~\cite{carvajal1993}. Symmetry-allowed magnetic structures were generated using the program \texttt{BasIreps}~\cite{basireps}.

Zero-field $\mu$SR measurements were performed on the MUSR spectrometer at the ISIS Neutron and Muon Source (STFC Rutherford Appleton Laboratory, UK). Powder samples were mounted on a high-purity silver plate using GE varnish and covered with silver foil. Measurements were conducted over 0.1--100\,K using cryostat and dilution refrigerator inserts.
\begin{figure}[ht]
	\begin{center}
		\includegraphics[width=1\columnwidth]{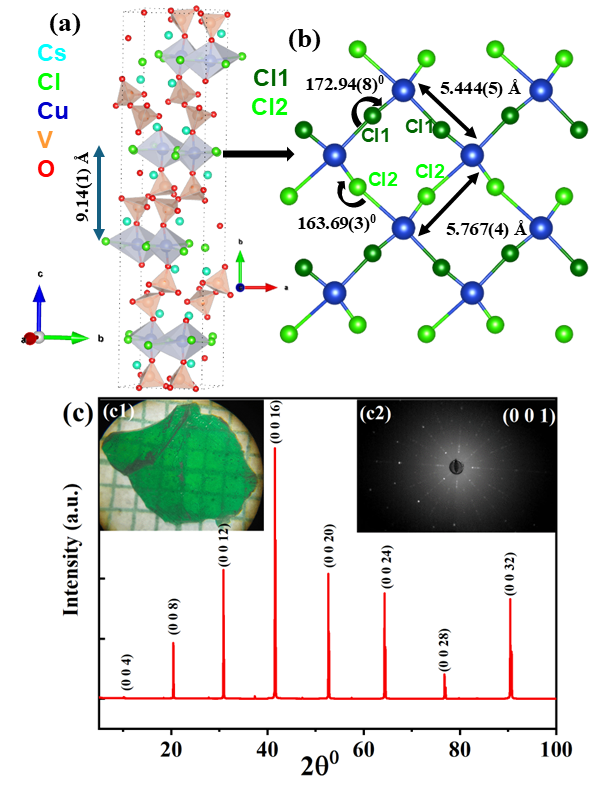}
		\caption{(a) Crystal structure of CCCVO viewed along the crystallographic direction, showing CuCl$_4$ square-lattice layers separated by nonmagnetic VO$_4$ tetrahedra and Cs ions. (b) Arrangement of Cu$^{2+}$ ions within the CuCl$_4$ square lattice, showing the two inequivalent Cl sites, Cl1 and Cl2, and the corresponding Cu--Cl--Cu bond angles and Cu--Cu distances associated with the two nearest-neighbor exchange pathways. (c) Room-temperature $\theta$--$2\theta$ X-ray diffraction pattern measured from the flat surface of a plate-like single crystal. Only $(00l)$ reflections are observed, consistent with the platelet morphology of the crystals. Insets: (c1) optical image of a green plate-like single crystal placed on a millimeter-grid background and (c2) Laue back-reflection pattern measured along the $[001]$ direction, confirming the high crystalline quality and orientation of the crystal. The crystal structures were visualized using VESTA~\cite{vesta}.}
		\label{cccvo1}
	\end{center}
\end{figure}
\section {Results and discussion}
\label{res}
\subsection{Crystal structure}
\label{cs}

Figure~\ref{cccvo1}(a) shows the room-temperature $P4_12_12$ crystal structure of CCCVO. Each Cu$^{2+}$ ion is coordinated by four Cl and two O atoms, forming elongated CuO$_2$Cl$_4$ octahedra. Within the ab plane, these octahedra form a network of corner-sharing CuCl$_4$ plaquettes that defines a quasi-square network of Cu ions [Fig.~\ref{cccvo1}(b)]. The two inequivalent Cu--Cl$_1$--Cu and Cu--Cl$_2$--Cu superexchange pathways exhibit bridging angles of 163.69(3)$^\circ$ and 172.94(8)$^\circ$, respectively, resulting in a slight anisotropy of in-plane Cu--Cu separations of 5.444(5) and 5.767(4)\,\AA. The Cu layers are separated by Cs ions and zigzag chains of nonmagnetic VO$_4$ tetrahedra, resulting in an interlayer spacing of approximately 9\,\AA\ and a pronounced quasi-two-dimensional magnetic character. Additional crystallographic parameters, including the refined structural details at other temperatures are provided in the Supplementary Material~\cite{CCCVO_Supp}.

The quality and orientation of the as-grown single crystals were examined using X-ray diffraction and Laue back-reflection. Figure~\ref{cccvo1}(c) shows the $\theta$--$2\theta$ diffraction pattern measured from the flat surface of a plate-like single crystal, in which only $(00l)$ reflections are observed. This confirms that the large crystal faces are perpendicular to the crystallographic $c$ axis, consistent with the platelet morphology. The corresponding Laue back-reflection pattern [Fig.~\ref{cccvo1}(c2)] exhibits sharp, well-defined diffraction spots characteristic of a high-quality single crystal oriented along the [$001$] direction. These measurements establish the crystallinity and orientation of the crystals used for the anisotropic magnetic and thermodynamic measurements.

\begin{figure}
	\begin{center}
		\includegraphics[width=1\columnwidth]{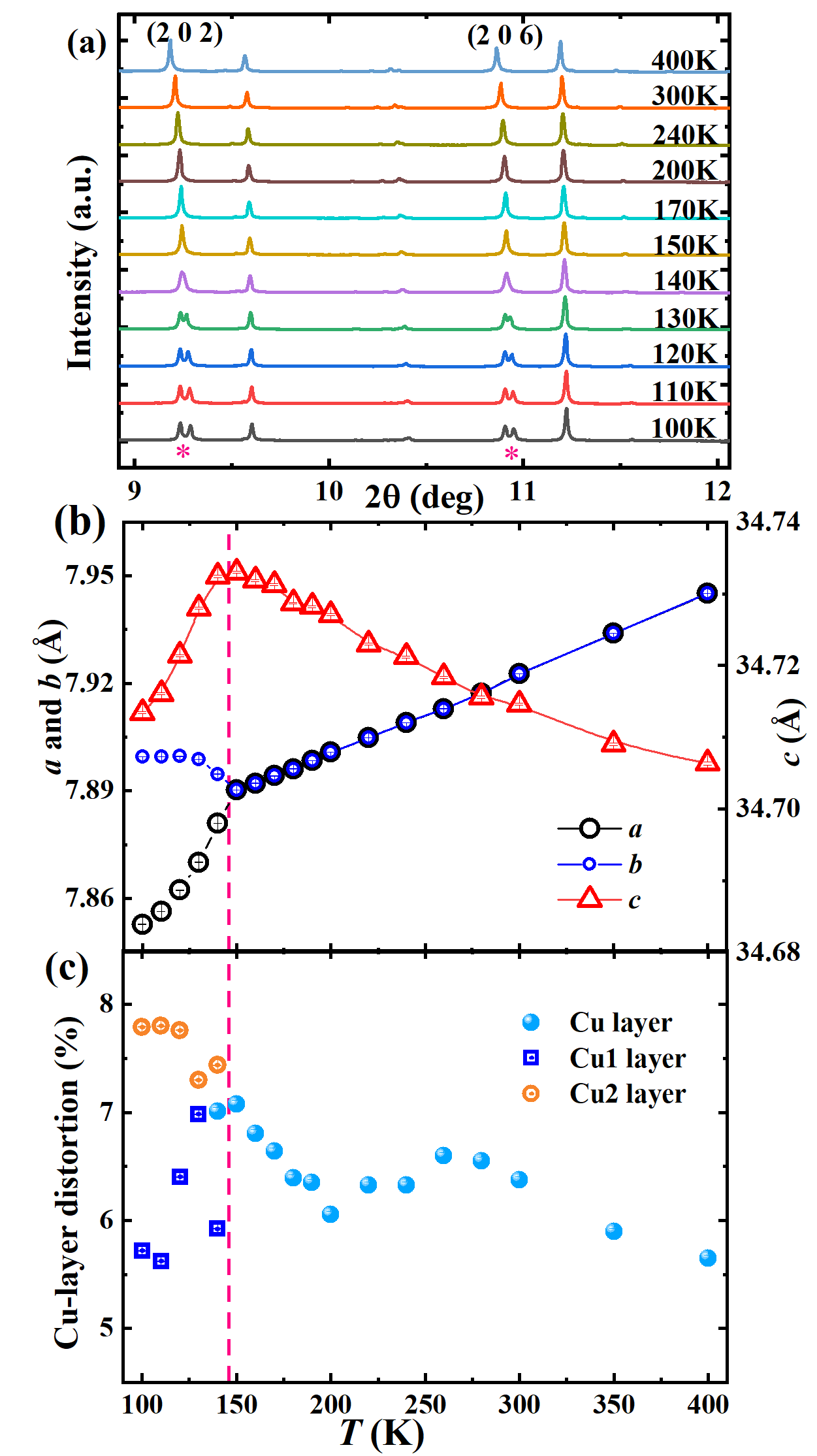}
		\caption{(a) High-resolution synchrotron powder X-ray diffraction patterns of crushed single crystals of CCCVO ($\lambda = 0.6199$~\AA) collected over the temperature range 100–400\,K. (b) Temperature dependence of the resulting lattice parameter. The tetragonal-to-orthorhombic ($P4_12_12 \rightarrow P2_12_12_1$) transition is marked by the splitting of the $a$ and $b$ lattice parameters. The thermal expansion along the $c$-axis reverses at the transition. (c) Temperature dependence of the Cu-layer distortion. Sky-blue circles represent the distortion of the Cu layer in the tetragonal phase, while blue squares and orange circles represent the distortions of the inequivalent Cu1 and Cu2 layers, respectively, in the orthorhombic phase. The dashed lines in panels (b) and (c) mark the structural transition temperature, (T$_s \approx 146$) K.
}
		\label{SXRD}
	\end{center}
\end{figure}

Figure~\ref{SXRD} shows a detail of the synchrotron powder X-ray diffraction patterns collected between 100 and 400\,K. The splitting of the $(202)/(022)$ and $(206)/(026)$ reflection pairs upon cooling below $T_\mathrm{s}\approx140$\,K establishes the onset of an orthorhombic distortion, with the orthorhombic $a$ and $b$ axes aligned along the parent tetragonal axes. Rietveld refinements are well described by the tetragonal space group $P4_{1}2_{1}2$ (No.~92) above the transition and its orthorhombic subgroup $P2_{1}2_{1}2_{1}$ (No.~19) below $T_{\rm s}\approx140$\,K. The transition is further characterized by the splitting of the cell parameters shown in Fig.~\ref{SXRD}(b). Interestingly, the thermal expansion along the $c$-axis reverses at $T_\mathrm{s}$.

The magnitude of the distortion is quantified by the orthorhombicity parameter
\begin{equation}
	\delta = \frac{2(b-a)}{a+b},
\end{equation}
which reaches only $\delta\approx0.6\%$ at 100\,K [$a=7.853(1)$\,\AA, $b=7.899(2)$\,\AA]. The distortion of the lattice itself is therefore rather weak. However, the Cu--Cu spacing in the quasi-square networks depends not only on the cell parameters but also on the ionic positions. Fig.~\ref{SXRD}(c) shows the effective distortion of the square networks, in analogy to the definition of $\delta$. Evidently, the system deviates from ideal square plaquettes by approximately 5--7\%, already in the tetragonal state. Crucially, the loss of $C_4$ symmetry at $T_\mathrm{s}$ lifts the equivalence of adjacent Cu layers (Cu1 and Cu2). While the refinement of the two layers is correlated with other atomic positions, one robust conclusion of the analysis in Fig.~\ref{SXRD}(c) is that the orthorhombic distortion in fact somewhat releases the distortion of the Cu1 square networks.

The structural transition is also reflected in the lattice dynamics. Temperature-dependent THz spectra (see Supplemental Material~\cite{CCCVO_Supp}) show a pronounced evolution of the phonon modes across $T_{\rm s}$, with two additional modes that emerge below the transition. This evolution is consistent with the lowering of lattice symmetry and provides complementary spectroscopic evidence for the structural transition identified by synchrotron X-ray diffraction.
 
\begin{figure*}
	\begin{center}
		\includegraphics[width=2\columnwidth]{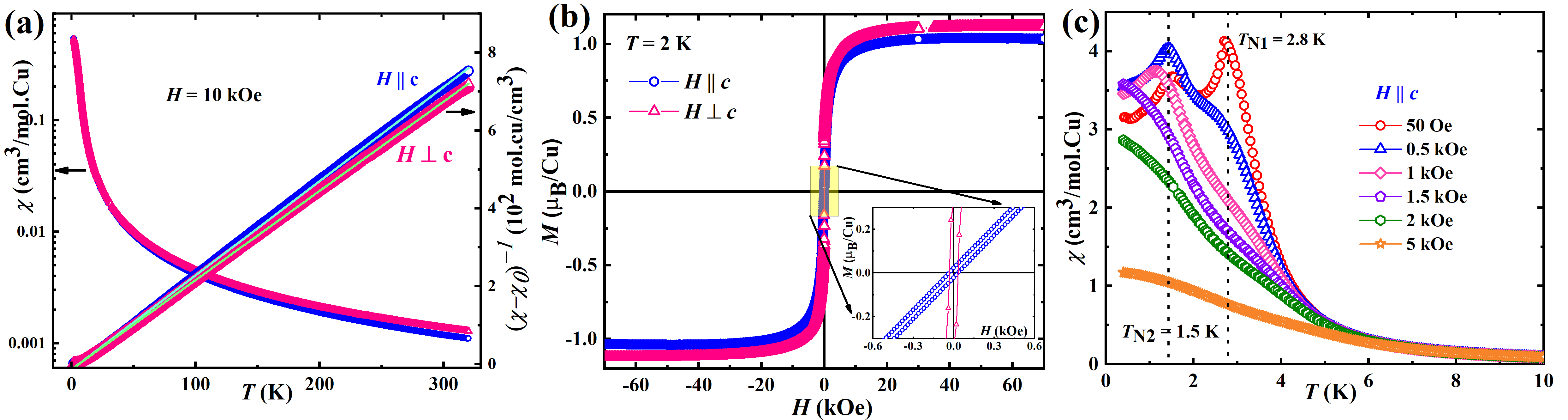}
		\caption{(a) Temperature dependence of the magnetic susceptibility $\chi(T)$ of CCCVO measured in in-plane and out-of-plane fields of $H = 10$\,kOe. The solid lines indicate Curie--Weiss fits to the high-temperature data. (b) Isothermal magnetization $M(H)$ of CCCVO measured at 2\,K with in-plane and out-of-plane fields. (c) Low-temperature out-of-plane DC magnetic susceptibility of CCCVO measured at various applied fields, up to 5\,kOe.}
		\label{MT}
	\end{center}
\end{figure*}
\subsection{Magnetization}
\label{mag}

Temperature- and field-dependent DC magnetometry allows characterizing the magnetic interactions and low-temperature ordering behavior of CCCVO. Fig.~\ref{MT}(a) shows DC susceptibility measured in a field of $H = 10$\,kOe applied in-plane and out-of-plane. At high temperatures, the susceptibility follows Curie--Weiss behavior, yielding positive Curie–Weiss temperatures of $\theta_{\mathrm{CW}}$= 7.6 and 7.8 K for $H\perp c$ and $H\parallel c$, respectively. These values indicate dominant ferromagnetic interactions, while the extracted effective magnetic moments are 1.86 and 1.80 $\mu_{\mathrm B}/\mathrm{Cu}$ for $H \perp c$ and $H \parallel c$, respectively, which are close to the expected spin-only value of 1.73 $\mu_{\mathrm B}/\mathrm{Cu}$ for Cu$^{2+}$. More detailed fit results are quoted in the Supplemental Material~\cite{CCCVO_Supp}.  

The magnetization at 2\,K approaches $1\,\mu_B$/Cu for both field orientations [Fig.~\ref{MT}(b)], with only weak anisotropy.The absence of hysteresis suggest that the long-ranged order does not involve pinned ferromagnetic domains. Nevertheless, the rapid approach to saturation, together with the positive $\theta_{CW}$, supports that ferromagnetic interactions play a significant role.

The low-temperature susceptibility exhibits two distinct anomalies at $T_{N1}\approx2.8$\,K and $T_{N2}\approx1.5$\,K [Fig.~\ref{MT}(c)]. Both are rapidly suppressed by fields of order 2\,kOe, which confirms that the low-temperature magnetic state can be easily polarized. In the context of a layered crystal, the apparent separation between $\theta_{CW}$ and $T_\mathrm{N1,2}$ can be assigned to a separation between the in-plane (ferromagnetic) and out-of-plane (antiferromagnetic) exchange energy scales. Further information on the ordering process can be inferred from heat-capacity, NMR, $\mu$SR, and neutron diffraction measurements.

\subsection{Heat Capacity}
\label{heat_capacity}

\begin{figure}[ht]
	\begin{center}
		\includegraphics[width=1\columnwidth]{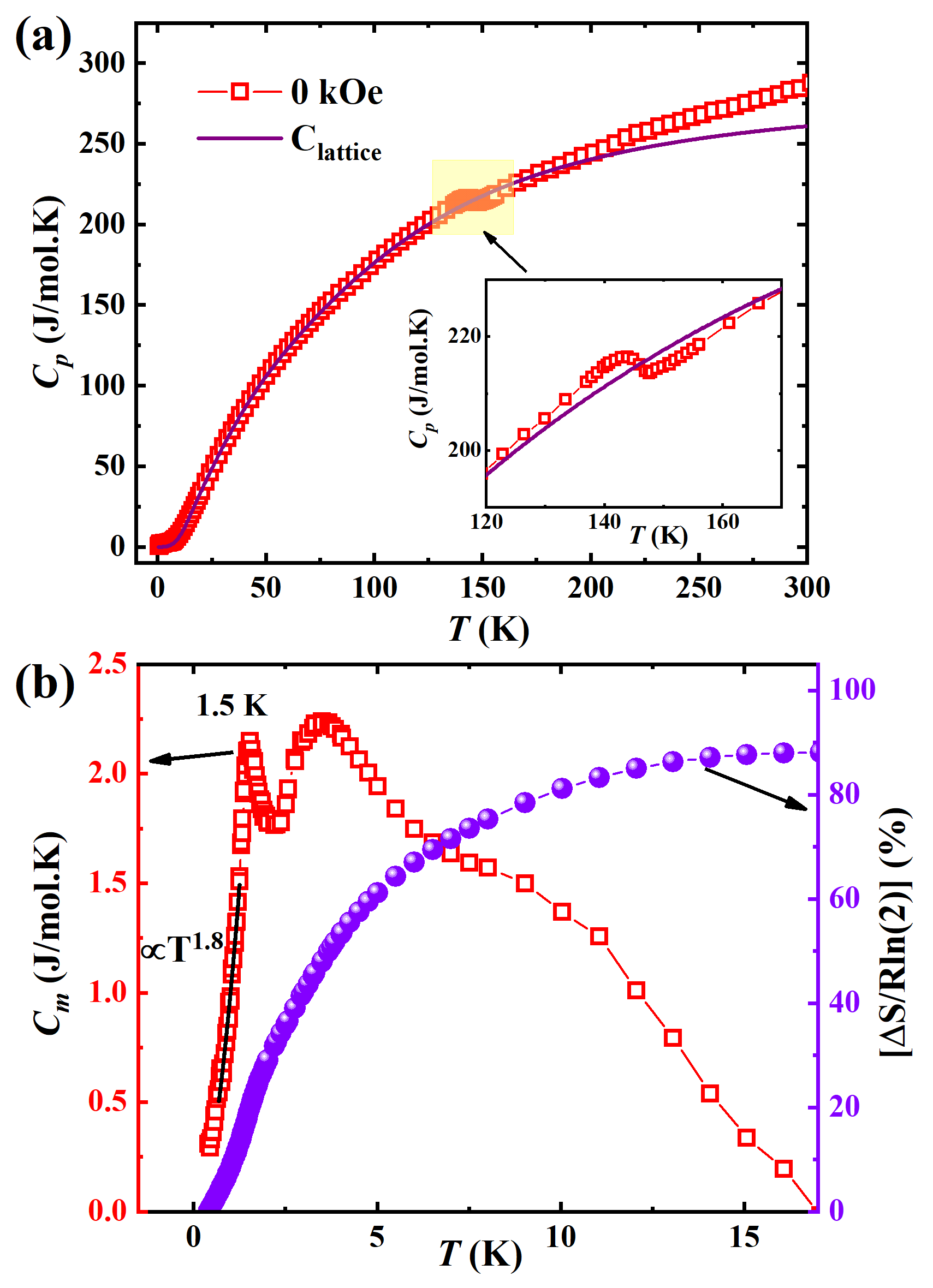}
		\caption{(a) Temperature-dependent heat capacity of CCCVO measured in zero magnetic field. The red open squares represent the measured total heat capacity, while the solid violet line represents the lattice contribution estimate from a Debye–Einstein model. The inset shows an enlarged view of the heat-capacity anomaly near the structural transition. (b) The magnetic heat capacity obtained by subtracting the lattice contribution from the total heat capacity, together with the temperature dependence of the magnetic entropy $\Delta S/R\ln(2)$ (purple symbols). The low-temperature magnetic heat capacity can be approximated by $C_{\mathrm{m}}\propto T^{1.8}$.}
		\label{cp}
	\end{center}
\end{figure}

Heat-capacity measurements were performed to investigate the thermodynamic response of CCCVO across its structural and magnetic transitions. As shown in Fig.~\ref{cp}(a), the total heat capacity exhibits a sharp $\lambda$-type anomaly at $T_{\mathrm{N2}}\approx1.5$\,K, which provides thermodynamic evidence for the magnetic re-ordering transition. A broad anomaly is also observed at the $T_\mathrm{s}=146$\,K structural transition identified by synchrotron X-ray diffraction. At higher temperatures, the heat capacity is dominated by lattice (phonon) contributions.
The lattice contribution, $C_{\mathrm{ph}}(T)$, was estimated using a combined Debye--Einstein model fitted to the zero-field data in the temperature range 17--109\,K. The fitted lattice contribution was extrapolated to lower temperatures and subtracted from the measured total heat capacity to obtain the magnetic contribution, $C_{\mathrm{m}}(T)$. Detailed fit results are provided in the Supplemental Material~\cite{CCCVO_Supp}.

The magnetic heat capacity [Fig.~\ref{cp}(b)] exhibits a broad contribution extending up to approximately 8,K, consistent with the dominant ferromagnetic energy scale inferred from $\theta_{\rm CW}$, indicating the development of short-range magnetic correlations well above the magnetic transitions. A broader feature is observed around $T_{\mathrm{N1}}\simeq2.8$\,K, followed by a sharp $\lambda$-type anomaly at $T_{\mathrm{N2}}\simeq1.5$\,K, marking the lower-temperature thermodynamic transition.

The magnetic entropy change, $\Delta S_{\mathrm{m}}$, was obtained by integrating $C_{\mathrm{m}}/T$. As shown in Fig. ~\ref{cp}(b), the entropy approaches $R\ln 2$ by approximately 15 K, with about 89\% of the expected spin-$1/2$ entropy recovered within the experimental uncertainty and integration range. A substantial fraction of the entropy is released above $T_{\mathrm{N2}}$, consistent with the development of magnetic correlations above the lower-temperature ordering transition.

Below approximately 1~K, the zero-field magnetic heat capacity follows an approximate power-law behavior, $C_m\propto T^{1.8}$.  This noninteger exponent suggests a low-energy excitation spectrum that deviates from that expected for a simple three-dimensional spin-wave description. It may be related to the quasi-two-dimensional magnetic interactions in CCCVO; however, the limited temperature range does not permit a unique microscopic interpretation.

\begin{figure}[ht]
	\centering
	\includegraphics[width=1\columnwidth]{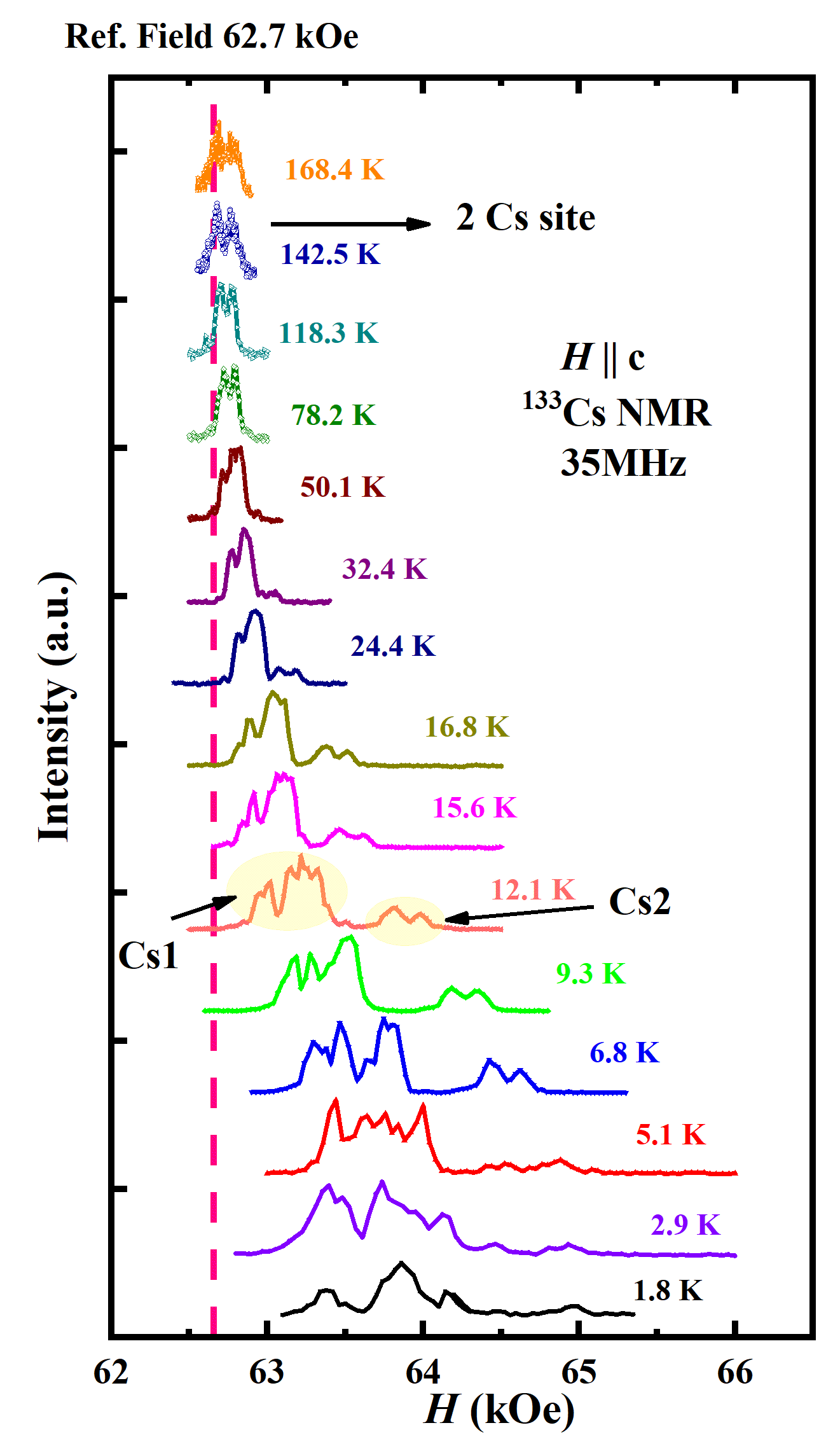}
	\captionsetup{width=0.9\linewidth}
	\caption{Temperature evolution of the field-swept $^{133}$Cs NMR spectra measured at $\nu=35$~MHz with $H\parallel c$ in the temperature range 1.8--168.4~K. The pink dashed line marks the zero-shift reference field. At high temperatures, the spectra are consistent with two crystallographically distinct Cs sites. At lower temperatures, the spectra broaden and develop additional structure, with the two Cs contributions becoming clearly distinguishable, as indicated by Cs1 and Cs2 at 12.1~K.}
	\label{nmr1}
\end{figure}
\subsection{Nuclear Magnetic Resonance}
\label{nmr}
    
To probe the local magnetic response and low-energy spin dynamics of CCCVO, $^{133}$Cs NMR measurements were performed on a high-quality single crystal. The $^{133}$Cs nucleus has a nuclear spin $I = 7/2$, a gyromagnetic ratio $\gamma/2\pi = 5.58442$~MHz/T, and 100\% natural abundance. NMR experiments were performed with the external magnetic field applied parallel to the crystallographic $c$-axis ($H \parallel c$).

Field-swept $^{133}$Cs NMR spectra were recorded at a fixed frequency $\nu = 35$\,MHz over the temperature range 2--180\,K. A nonmagnetic Cs$_2$CO$_3$ powder was used as a zero-shift reference to determine the reference field $H_{\mathrm{ref}}$. At room temperature, the crystal structure of CCCVO contains two crystallographically inequivalent Cs sites per unit cell, denoted Cs1 and Cs2. Since $^{133}$Cs is a quadrupolar nucleus ($I = 7/2$) located in a non-cubic environment, up to seven quadrupolar satellite transitions are, in principle, expected for each Cs site~\cite{abragam1961}. However, no well-resolved quadrupolar satellites are observed in the measured spectra. This absence is attributed to the small quadrupolar coupling frequency and significant magnetic line broadening. 

At high temperatures, the spectra are dominated by two resonances corresponding to the inequivalent Cs1 and Cs2 sites. Upon cooling, the NMR spectra broaden progressively and develop additional spectral features, reflecting the increasing complexity of the local magnetic environment as magnetic correlations develop. The spectra were analyzed using Gaussian line shapes to track the temperature evolution of the resonance positions and asigned assigned to the Cs1 and Cs2 sites. Fig.~\ref{nmr1} shows the temperature evolution of the $^{133}$Cs NMR spectra.

\begin{figure}[ht]
	\centering
	\includegraphics[width=1\columnwidth]{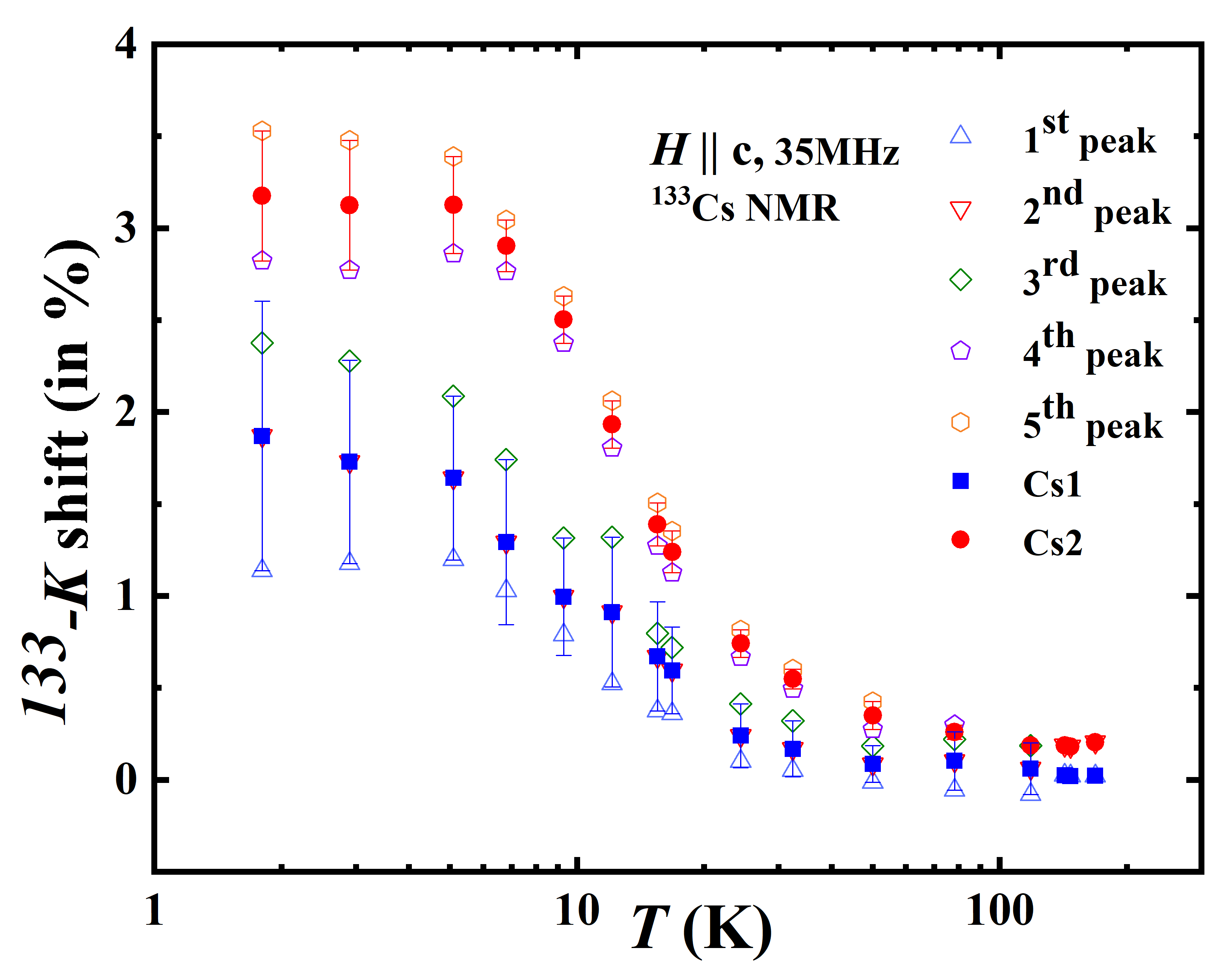}
	\captionsetup{width=0.9\linewidth}
	\caption{(a) Temperature dependence of the $^{133}$Cs NMR shift $K(T)$ for the two Cs sites in CCCVO.}
	\label{nmr2}
\end{figure}

The temperature-dependent NMR shift $K(T)$ for each Cs site was extracted from the resonance field positions using
\begin{equation}
	K(T) = \frac{H_{\mathrm{ref}} - H(T)}{H(T)},
	\label{eq:shift}
\end{equation}
where $H(T)$ is the resonance field at temperature $T$ and $H_{\mathrm{ref}} = 62.7$\,kOe is the zero-shift reference field. The NMR shift directly probes the local static susceptibility of the Cu$^{2+}$ electronic spins at the Cs sites. The resulting $K(T)$ data are shown in Fig.~\ref{nmr2}.

To quantify the hyperfine interaction between the $^{133}$Cs nuclei and the Cu$^{2+}$ electronic spins, a Clogston--Jaccarino analysis was performed by plotting the NMR shift $K(T)$ against the bulk magnetic susceptibility $\chi(T)$. The detailed analysis and corresponding plots are provided in the Supplemental Material~\cite{CCCVO_Supp}. The temperature dependence of the NMR shift is predominantly governed by the Cu$^{2+}$ spin susceptibility. The approximately linear $K$--$\chi$ relation between 16 and 170 K yields hyperfine coupling constants of $A_{\mathrm{hf}}=-0.82(5)$ and $-1.58(2)$\,kOe/$\mu_\mathrm{B}$ for Cs1 and Cs2, respectively. The different hyperfine coupling constants reflect inequivalent transferred-hyperfine coupling pathways for the two Cs sites. The negative hyperfine coupling constants indicate that the hyperfine fields at the Cs nuclei are antiparallel to the Cu$^{2+}$ moments.

\begin{figure}[ht]
	\centering
	\includegraphics[width=1\columnwidth]{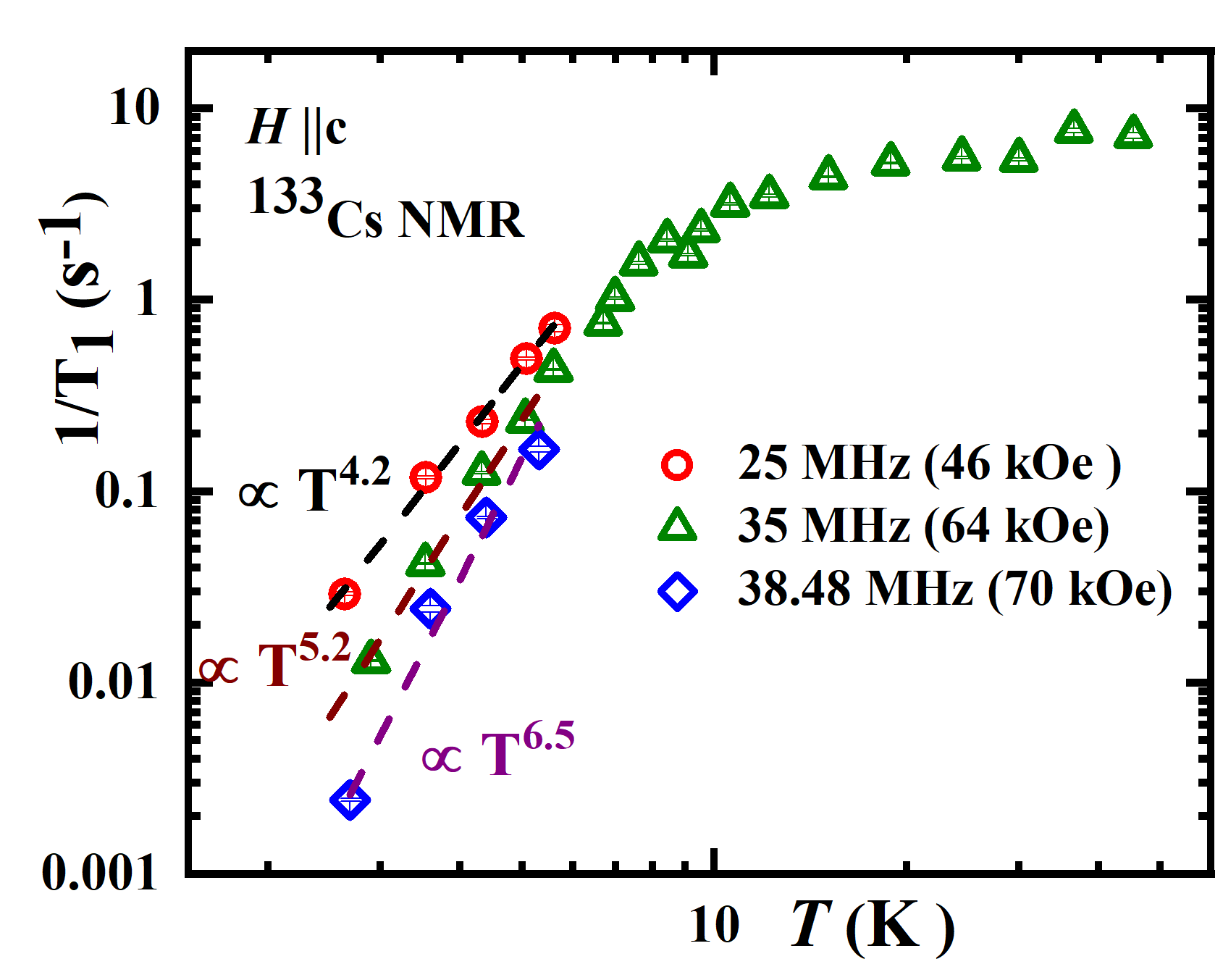}
	\captionsetup{width=0.9\linewidth}
	\caption{Log--log plot of temperature dependence of the $^{133}$Cs spin--lattice relaxation rate $1/T_1$ measured at 25, 35, and 38.48 MHz, corresponding to magnetic fields of 46, 64, and 70 kOe, respectively. Dashed lines represent power-law fits $1/T_1 \propto T^{n}$.}
	\label{t1}
\end{figure}

To probe the low-energy spin dynamics, the $^{133}$Cs spin--lattice relaxation rate, $1/T_1$, was determined from saturation-recovery measurements. The recovery curves are well described by a single-exponential function over the measured temperature range, indicating a relatively homogeneous relaxation environment at the Cs1 site; representative recovery curves and fits are shown in the Supplemental Material~\cite{CCCVO_Supp}. Fig.~\ref{t1} shows the temperature dependence of $1/T_1$ measured at 35\,MHz with the magnetic field applied parallel to the crystallographic $c$-axis. At high temperatures ($T\gtrsim20$ K), $1/T_1$ is nearly temperature independent, consistent with fast paramagnetic spin fluctuations. Upon cooling, $1/T_1$ decreases and exhibits a pronounced suppression below approximately 8\,K. This temperature scale coincides with the broad magnetic contribution in $C_{\mathrm{m}}(T)$ and the onset of ESR linewidth broadening, suggesting a progressive suppression of low-energy spin fluctuations as magnetic correlations develop.

To investigate the field dependence of the low-temperature spin dynamics, $1/T_1$ was measured at different NMR frequencies corresponding to applied fields of 25\,MHz (46\,kOe), 35\,MHz (64\,kOe), and 38.48\,MHz (70\,kOe). At low temperatures, $1/T_1$ [Fig.~\ref{t1}] follows a power-law dependence, $1/T_1\propto T^n$, with the exponent increasing from approximately 4.2 to 6.5 with increasing field, indicating a progressive suppression of low-energy spin fluctuations, consistent with field-induced spin polarization. No pronounced anomalies are observed in either the Knight shift or $1/T_1$ near $T_{\mathrm{N1}}$ and $T_{\mathrm{N2}}$, consistent with the suppression of these anomalies at the relatively high fields employed in the NMR measurements.

\subsection{Neutron powder diffraction}
\label{npd}

To characterize the long-range magnetic order in CCCVO, neutron powder diffraction (NPD) measurements were performed at 4 K, 2 K, and 50\,mK. High-statistics data were collected at these three temperatures, while the temperature evolution of the magnetic scattering was additionally investigated between 100\,mK and 2.2\,K. Additional experimental details are discussed in the Supplemental Material~\cite{CCCVO_Supp}. Figure~\ref{npd1}(a) shows the 4\,K diffraction pattern and its Rietveld refinement, which confirms the orthorhombic nuclear structure established by synchrotron X-ray diffraction. This refinement was used as the nuclear reference for analyzing the low-temperature magnetic scattering. To isolate the magnetic contribution, the 4\,K pattern was subtracted from the low-temperature data. The resulting 50\,mK and 2\,K difference patterns are shown in Fig.~\ref{npd1}(b,c). The comparison of the 50\,mK and 2\,K magnetic intensities in Fig.~\ref{npd1}(c) emphasizes that weak magnetic scattering at the same positions is already present in the intermediate phase ($T_\mathrm{N2}<T<T_\mathrm{T1}$).

\begin{figure}[ht]
	\centering
	\includegraphics[width=1\columnwidth]{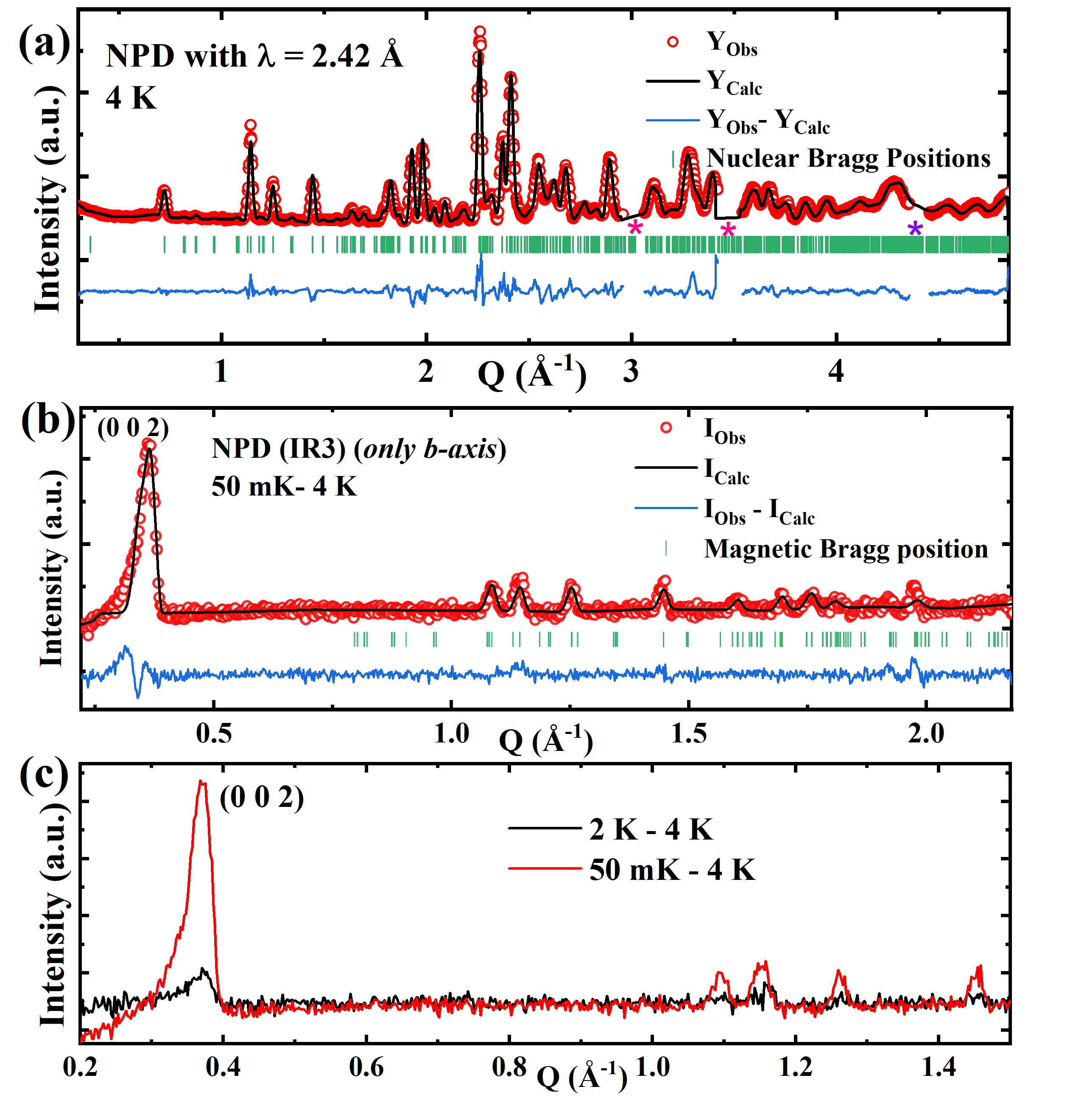}
	\captionsetup{width=0.9\linewidth}
	\caption{(a) Rietveld refinement of the NPD pattern of CCCVO collected at 4 K ($\lambda$=2.42\,\AA). Asterisk markers indicate regions excluded due to scattering from the Cu sample holder and the Al dilution-refrigerator insert. (b) Magnetic refinement of the 50\,mK–4\,K difference pattern using the IR3 model with Cu moments along the $b$-axis. (c) Low-angle regions of the 2\,K–4\,K and 50\,mK–4\,K difference patterns, illustrating that finite magnetic Bragg scattering at the same positions is already observed 2\,K.}
	\label{npd1}
\end{figure}

All observed magnetic reflections can be indexed using the propagation vector, $\mathbf{k}=(0,0,0)$. For the Cu sites in the orthorhombic $P2_12_12_1$ structure, the symmetry analysis yields four allowed irreducible representations (IR) for $\mathbf{k}=(0,0,0)$. As discussed in the Supplemental Material~\cite{CCCVO_Supp}, IR3 provides the best agreement with the experimental magnetic difference patterns.

\begin{figure}[ht]
	\centering
	\includegraphics[width=1\columnwidth]{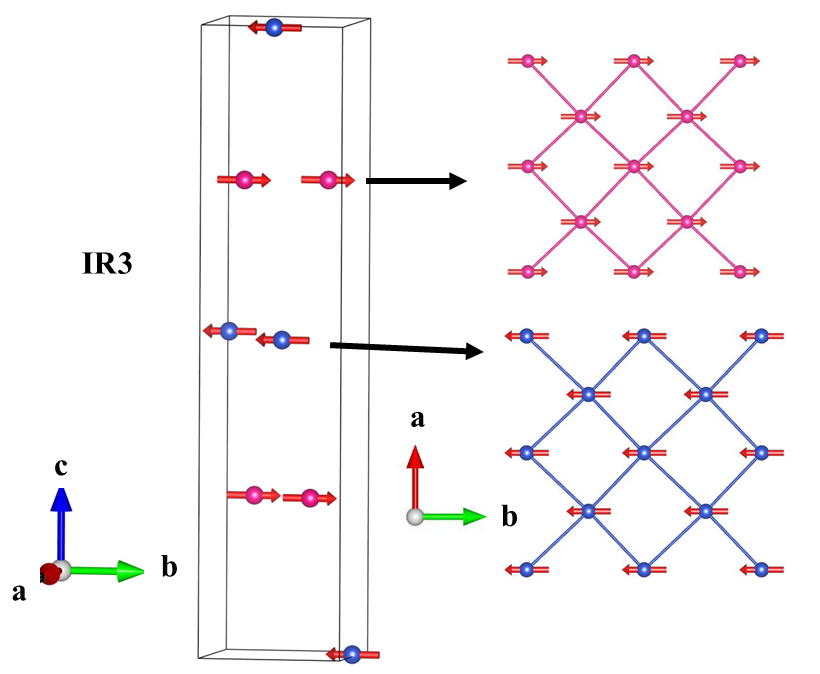}
	\captionsetup{width=0.9\linewidth}
	\caption{Refined magnetic structure of CCCVO within the orthorhombic (P2$_1$2$_1$2$_1$) unit cell. Pink and blue spheres represent the two inequivalent Cu sites, and arrows indicate the ordered magnetic moments aligned along the $b$ axis. The moments are ferromagnetically aligned within each Cu layer and antiferromagnetically coupled along the $c$ axis. The right panels show the corresponding in-plane magnetic arrangements.}
	\label{npd2}
\end{figure}

The magnetic structure was refined using the symmetry-allowed IR3 model, in which the Cu moments are oriented along the crystallographic $b$ axis. The refined ordered Cu moment is 0.8227(49),$\mu_B/\mathrm{Cu}$, with a magnetic (R)-factor of (12.5\%). Inspection of the weak magnetic reflections near Q $\simeq 1.6\,\AA^-1$ and 1.76\,\AA$^-1$ further supports this magnetic model, indicating that the Cu moments are preferentially oriented along the crystallographic $b$ axis (see Supplemental Material~\cite{CCCVO_Supp} for details). The refined IR3 structure is shown in Fig.~\ref{npd2}, with ferromagnetic alignment of Cu moments within the $ab$ planes and antiferromagnetic stacking along the $c$ axis. The two crystallographically inequivalent Cu sites therefore carry oppositely oriented moments of similar magnitude. Allowing the two Cu sites to refine with independent moment magnitudes does not improve the fit and instead leads to an unstable refinement, indicating that this degree of freedom cannot be resolved within the present data. The refined ordered moment is approximately $0.82\,\mu_{\rm B}$/Cu at 50~mK.

\begin{figure}[ht]
	\centering
	\includegraphics[width=1\columnwidth]{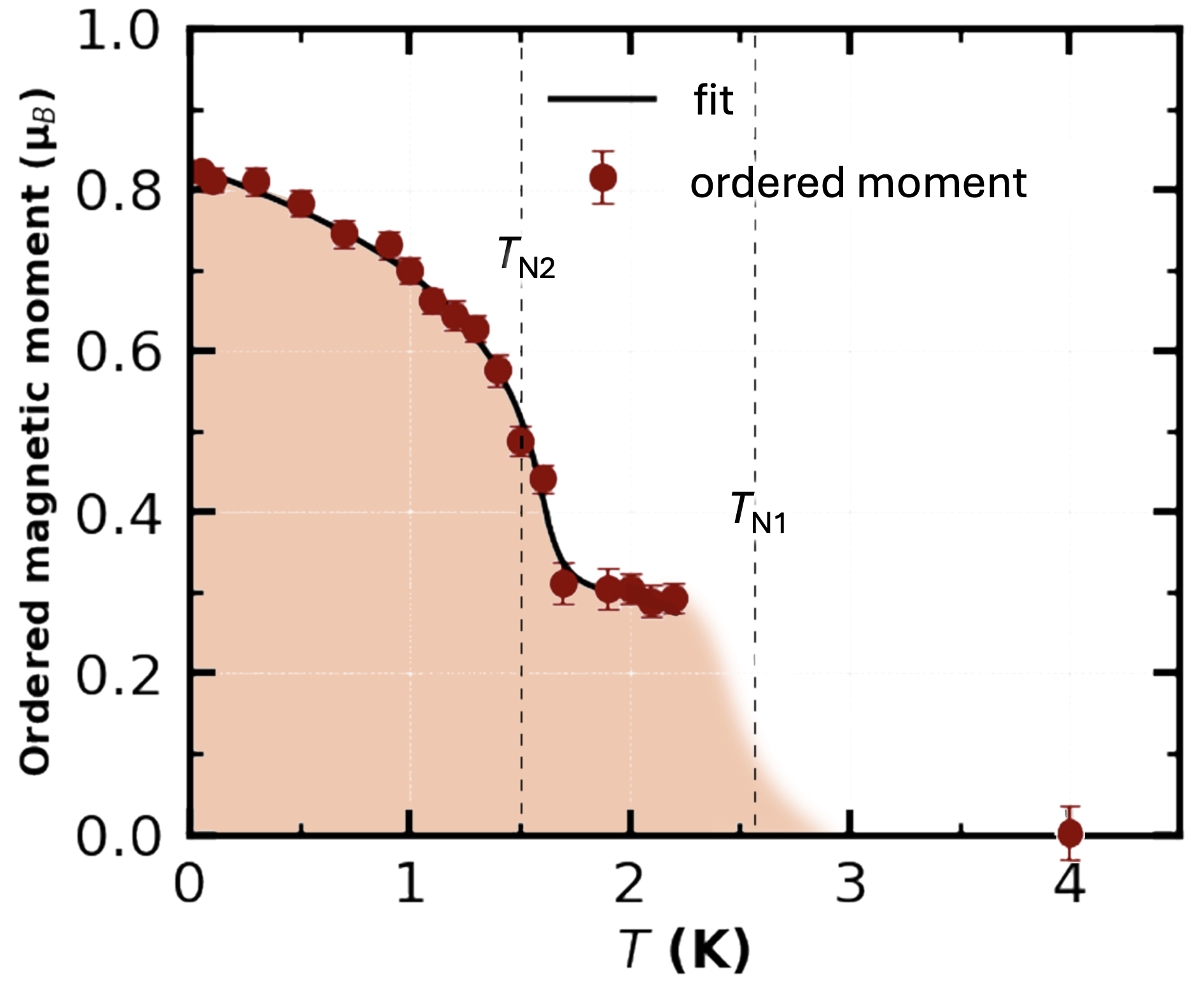}
	\captionsetup{width=0.9\linewidth}
	\caption{Temperature dependence of the ordered magnetic moment extracted from the magnetic (002) Bragg reflection. The solid line represents a fit using a critical power-law order-parameter function convoluted with a Lorentzian distribution of transition temperatures (see Supplemental Material~\cite{CCCVO_Supp}). The vertical dashed lines mark the two magnetic transition temperatures, ($T_\mathrm{N2}$) and ($T_\mathrm{N1}$). In the region where no experimental data is available, the shaded area suggests a putative temperature dependence inferred from the $\mu$SR characteristics.}
	\label{npd3}
\end{figure}

The temperature evolution of the ordered magnetic moment extracted from the magnetic $(002)$ Bragg reflection is shown in Fig.~\ref{npd3}. Since the integrated intensity of a magnetic Bragg peak is proportional to the square of the ordered moment, the extracted moment directly reflects the magnetic order parameter. The ordered moment decreases rapidly upon warming through $T_{N2}\approx1.5$~K but remains finite, approximately $0.3\,\mu_{\rm B}$/Cu, at 2.2~K. No magnetic Bragg intensity is observed at 4~K. The persistence of a finite magnetic Bragg intensity above $T_\mathrm{N2}$ suggests that the system develops at least partial long-range magnetic order already at $T_\mathrm{N1}$, followed by an order--order transition at $T_\mathrm{N2}$.

To quantify the temperature evolution of the ordered moment, the data were fitted using a critical power-law order-parameter function convoluted with a Lorentzian distribution of transition temperatures (see Supplemental Material~\cite{CCCVO_Supp}). The fit yields an effective critical exponent of $\beta\approx0.289$, with $T_c=1.62$~K and $\Delta T_c=0.064$~K. These values provide a phenomenological description of the gradual development of magnetic order and are not intended to establish the critical behavior of the transition.

Overall, the NPD results establish a $\mathbf{k}=(0,0,0)$ magnetic structure, with ferromagnetic Cu moments along the orthorhombic $b$-axis and antiparallel alignment between adjacent (inequivalent) Cu layers. The evolution of the ordered moment across $T_{\mathrm{N1}}$ and $T_{\mathrm{N2}}$ indicates a gradual development of magnetic order.

\subsection{Muon spin relaxation}
\label{musr}

\begin{figure}
	\centering
	\includegraphics[width=1\columnwidth]{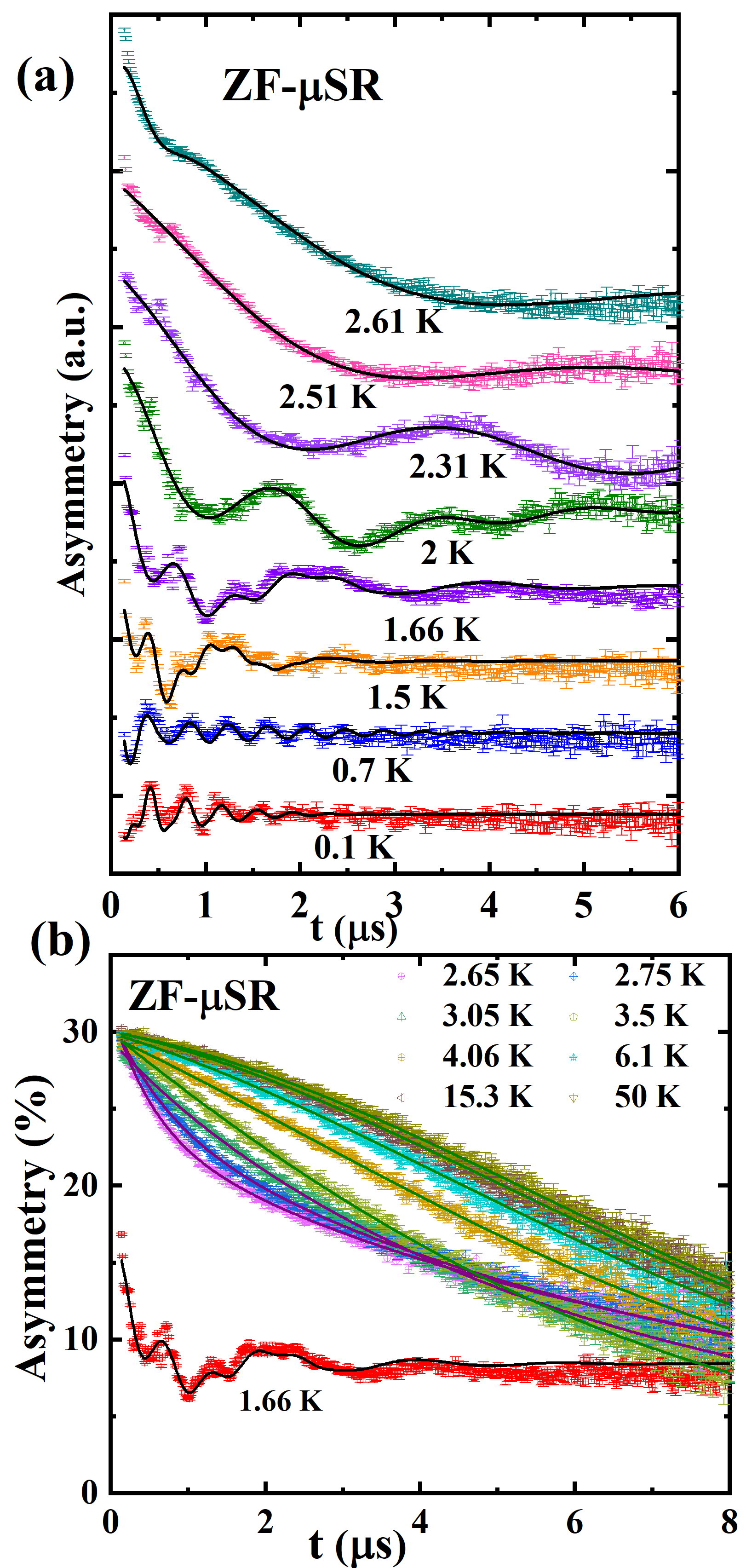}
	\caption{Zero-field (ZF) $\mu$SR time spectra of CCCVO measured at selected temperatures.
		(a) Low-temperature ZF-$\mu$SR spectra recorded below the magnetic ordering temperature $T_{\mathrm{N}} \simeq 2.6$\,K, shown with a vertical offset for clarity. Solid black lines represent fits using a double Gaussian-damped Bessel function.
		(b) ZF-$\mu$SR spectra in the temperature range 2.65--3.05\,K fitted with a sum of two exponential relaxation functions (solid wine-colored lines). At higher temperatures ($T \geq 3.5$\,K), the spectra are well described by a static Kubo--Toyabe function multiplied by an exponential relaxation term (solid olive-colored lines). Error bars represent one standard deviation.
	}
	\label{musr1}
\end{figure}

To probe the microscopic magnetic properties of CCCVO, including the development of internal magnetic fields and low-energy spin dynamics, zero-field (ZF) $\mu$SR measurements were performed over the temperature range 0.1--100\,K. Representative spectra measured below and above the magnetic ordering regime are shown in Fig.~\ref{musr1}. Below $\sim2.6$\,K, spontaneous oscillations develop together with a rapid loss of initial asymmetry [Fig.~\ref{musr1}(a)], indicating the formation of quasistatic internal magnetic fields at the muon stopping sites. The onset of these internal fields above $T_{N2}\simeq1.5$\,K is consistent with the neutron-diffraction results, which show magnetic Bragg scattering persisting above the lower-temperature transition.
\begin{figure*}
	\centering
	\includegraphics[width=2\columnwidth]{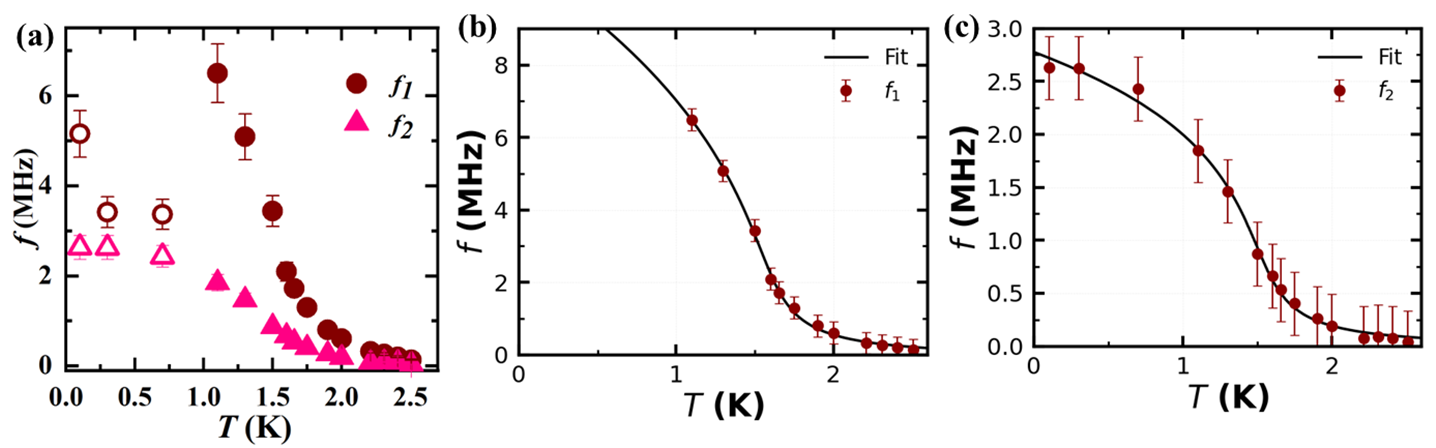}
	\caption{ Temperature dependence of the dominant muon precession frequencies extracted from ZF-$\mu$SR measurements.
		(a) Evolution of the two principal frequency branches. Data points below 1.1~K are shown as open symbols to indicate that the extracted frequencies in this temperature range are affected by instrumental limitations of the pulsed muon source. 
		(b,c) Expanded views of the temperature dependence of $f_1$ and $f_2$, respectively.
		The solid line represents the fit using a critical power-law order-parameter function convoluted with a Lorentzian distribution of transition temperatures (see Supplemental Material~\cite{CCCVO_Supp}). 
	}
	\label{musr2}
\end{figure*}

The oscillations observed below $\sim2.6$\,K are strongly damped and deviate from a simple cosine precession, indicating a broad distribution of internal magnetic fields at the muon stopping sites. Such behavior is naturally expected in CCCVO owing to the presence of multiple crystallographically inequivalent muon environments associated with the O and Cl ligands surrounding the magnetic Cu ions. The spectra are described phenomenologically by a Gaussian-damped Bessel function,

\begin{equation}
	A(t)=A_0\left[
	\frac{1}{3}
	+\frac{2}{3}J_0(\omega t+\phi)
	\exp\left(-\frac{\sigma^2t^2}{2}\right)
	\right],
	\label{eq:musr_bessel}
\end{equation}

where $\omega=2\pi f$ is the muon precession frequency, $\sigma$ characterizes the width of the internal-field distribution, and $J_0$ is the zeroth-order Bessel function. The Bessel function provides an effective phenomenological description of the broad quasistatic field distribution and does not by itself imply incommensurate magnetic order (see Supplemental Material~\cite{CCCVO_Supp}).

The temperature dependence of the two dominant muon-precession frequencies is shown in Fig.~\ref{musr2}(a). The local internal field is related to the precession frequency through $B_{\mathrm{int}}=2\pi f/\gamma_\mu$, where $\gamma_\mu$ is the muon gyromagnetic ratio. Both frequencies decrease continuously upon warming and disappear near the upper end of the magnetic-ordering regime. The frequency branches were analyzed using a critical power-law function convoluted with a Lorentzian distribution of transition temperatures (see Supplemental Material~\cite{CCCVO_Supp}). The fits yield $\beta=0.4$, $T_c=1.6$~K, and $\Delta T_c=0.15$~K for $f_1$ [Fig.~\ref{musr2}(b)], and $\beta=0.28$, $T_c=1.55$~K, and $\Delta T_c=0.15$~K for $f_2$ [Fig.~\ref{musr2}(c)]. The exponent for $f_2$ is close to that obtained from the NPD ordered moment, providing a consistent phenomenological description from local and bulk probes. The fitted $T_c$ values of 1.55 and 1.60 K are close to \(T_{\mathrm{N2}}\approx1.5\) K and are consistent with the characteristic temperature obtained from the NPD order-parameter analysis ($T_c=1.622$ K). This agreement provides a consistent description of the evolution of magnetic order from local $\mu$SR and bulk neutron-diffraction measurements. The higher temperature ($sim2.6$ K) at which spontaneous $\mu$SR oscillations become observable indicates that quasistatic internal fields develop over an extended temperature range.

In the temperature range 2.6--3.05 K, where the oscillatory component disappears upon warming, the spectra are described by two exponential relaxation components, indicating slow magnetic fluctuations and a broad distribution of fluctuation timescales near $T_{\mathrm{N1}}$. At higher temperatures ($T\geq3.5$ K), the spectra are well described by a static Gaussian Kubo--Toyabe function multiplied by an exponential relaxation term. The nearly temperature-independent field-distribution width, $\Delta\simeq0.11$ MHz, is consistent with relaxation dominated by static nuclear dipolar fields, with a weak additional contribution from electronic spin fluctuations. The temperature dependences of the relaxation rates, partial asymmetries, $\Delta$, and $\lambda$ are presented in the Supplemental Material~\cite{CCCVO_Supp}.

Overall, the $\mu$SR results reveal the development of quasistatic internal magnetic fields below approximately $\sim2.6$~K and slow magnetic fluctuations in the vicinity of $T_{N1}$. Together with the neutron-diffraction results, they support the development of magnetic order at $T_{N1}$, followed by a further evolution of the ordered state through $T_{N2}$.
  
\section {Discussion}
\label{discussion}

Layered Cu$^{2+}$ square-lattice systems provide interesting scenarios to investigate the interplay between low dimensionality, exchange interactions, and quantum fluctuations. In most Cu-based square-lattice compounds, the dominant interaction is antiferromagnetic, driven by strong superexchange through nearly linear Cu–ligand–Cu pathways. CCCVO provides a distinct case in which the magnetic interactions are predominantly ferromagnetic. The combination of its Jahn–Teller-distorted Cu$^{2+}$ coordination environment and Cu–Cl–Cu exchange pathways may favor ferromagnetic interactions within the Cu layers, consistent with the positive Curie–Weiss temperature, $\theta_{\rm CW}\simeq 7.7$ K, and the rapid approach to saturation in $M(H)$. Importantly, NPD provides direct microscopic evidence for ferromagnetic alignment of the Cu moments within the $ab$ planes. The resulting magnetic structure, with antiferromagnetic stacking of adjacent Cu layers along the $c$ axis, indicates the presence of weaker interlayer antiferromagnetic coupling.

The magnetic behavior of CCCVO is characterized by a hierarchy of energy scales, with $\theta_{\rm CW}\sim 8$ K exceeding $T_{\rm N1}\sim 2.8$ K and $T_{\rm N2}\sim 1.5$ K. Magnetic correlations develop well above the long-range ordering temperature, as evidenced by the combined thermodynamic and local-probe measurements. The broad magnetic heat-capacity contribution extending up to approximately 8\,K indicates the gradual development of short-range correlations. Consistently, ESR spectra exhibit substantial linewidth broadening below this temperature, while the $^{133}$Cs NMR shift and spin-lattice relaxation rate reveal changes in the local magnetic response and a progressive suppression of low-energy spin fluctuations. These observations identify approximately 8\,K as the characteristic temperature scale for the development of correlated spin dynamics within the Cu layers. The large separation between this scale and $T_{\rm N1}$ is consistent with the quasi-two-dimensional nature of the magnetic system, in which weak interlayer coupling suppresses three-dimensional ordering to lower temperatures.

The low-temperature magnetic behavior further reveals two distinct transitions at $T_\mathrm{N1}\simeq 2.8$ K and $T_\mathrm{N2}\simeq 1.5$ K. The anomaly in low-field susceptibility at $T_\mathrm{N1}$ is consistent with zero-field $\mu$SR results, which reveal enhanced muon-spin relaxation and the emergence of quasistatic internal magnetic fields below approximately 2.6\,K, indicating the onset of static magnetic order. This interpretation is supported by the NPD results, where finite magnetic Bragg intensity is already observed in the intermediate temperature regime between $T_\mathrm{N1}$ and $T_\mathrm{N2}$. The subsequent evolution of the magnetic Bragg intensity, which initially approaches a plateau before exhibiting a second pronounced order-parameter-like increase near $T_\mathrm{N2}$, coincides with the sharp anomaly in magnetic susceptibility and the $\lambda$-type peak in heat capacity. Thus, $T_\mathrm{N2}$ represents a further transition within an already magnetically ordered state rather than the initial onset of magnetic order. While the neutron data allow us to determine the low-temperature ground state, it remains unclear what competition of interactions causes the zero-field intermediate phase ($T_\mathrm{N2}$--$T_\mathrm{N1}$). The system shows strong short-ranged ferromagnetic correlations even above $T_\mathrm{N1}$, and the presence of a weak $(002)$ peak in the intermediate phase indicates that three-dimensional long-ranged magnetic order with an alternating stacking of spins along the $c$-axis has, at least partially, formed. As we detected no measurable chemical inhomogeneity, $T_\mathrm{N2}$ must then be assigned to a zero-field order-order transition that may, e.g., involve spin reorientation, without affecting the periodicity of the magnetic order. Zero-field competing magnetic ordered states have been reported in a range of Cu$^{2+}$ systems. However, the quasi-square lattices of CCCVO bear little resemblance to cases where the multi-step magnetic ordering mechanism can be assigned to geometric frustration~\cite{Zheng2005,Smaha2020,Chakkingal2024,Stödter2026}.
Notably, the orthorhombic structural transition renders the neighboring Cu layers crystallographically inequivalent, with Cu sites occupying distinct Wyckoff orbits. This symmetry lowering may give rise to inequivalent exchange pathways within and between the Cu layers, potentially introducing competing interactions that contribute to the observed intermediate magnetic phase and the subsequent transition at $T_\mathrm{N2}$. However, establishing the role of these interactions in the successive magnetic transitions requires further investigation of the spin dynamics and exchange interactions~\cite{Kim2001}

The structural transition at $T_s\simeq146$ K introduces an additional aspect to the magnetic behavior of CCCVO. Although the crystallographic orthorhombic distortion is relatively weak, the Cu square networks exhibit appreciable local distortions already in the tetragonal phase. Below $T_s$, the loss of fourfold rotational symmetry produces two inequivalent Cu layers, whose local distortions exhibit distinct temperature dependences. This structural inequivalence may influence the magnetic anisotropy and the balance of exchange interactions within and between the Cu layers. However, the present results do not establish a direct microscopic link between the structural transition and the successive low-temperature magnetic transitions. Overall, CCCVO represents a rare quasi-two-dimensional Cu-based square-lattice magnet in which dominant ferromagnetic interactions within the Cu layers and weaker antiferromagnetic interlayer coupling give rise to successive magnetic transitions.

\section {Conclusion}
\label{conclusion}
In summary, we have established (CsCl)$_2$Cu(VO$_3$)$_2$ (CCCVO) as a quasi-two-dimensional Cu$^{2+}$ square-lattice magnet with dominant ferromagnetic interactions. Structural investigations reveal a tetragonal-to-orthorhombic transition at $T_s\simeq146$ K, rendering neighboring Cu layers crystallographically inequivalent. Thermodynamic and local-probe measurements reveal the development of short-range magnetic correlations below approximately 8\,K, well above the onset of static magnetic order near $T{\mathrm{N1}}\simeq2.8$ K. A further transition occurs at $T{\mathrm{N2}}\simeq1.5$ K, indicating a reorganization of the already ordered state, although its microscopic origin remains unresolved. Neutron powder diffraction establishes a $\mathbf{k}=(0,0,0)$ magnetic structure at low temperatures, characterized by ferromagnetic alignment within the Cu layers and antiferromagnetic stacking along the $c$ axis, with an ordered moment of $0.82(1),\mu{\rm B}$/Cu at 50 mK. These findings establish CCCVO as a rare realization of a quasi-two-dimensional ferromagnetic Cu$^{2+}$ square-lattice magnet exhibiting successive magnetic transitions and provide a platform for investigating the interplay between structural inequivalence and magnetic interactions.

\section*{Acknowledgments}
We acknowledge the use of various central facilities at IIT Bombay. M.J. would like to acknowledge the funding support for the Ph.D. fellowship DST-Inspire fellowship (IF180933) from the DST, Govt. of India. This work was partially supported by the Deutsche Forschungsgemeinschaft (DFG) within the Transregional Collaborative Research Center TRR 360 ``Constrained Quantum Matter", Project No. 492547816 (Augsburg, Munich, Stuttgart, Leipzig). We thank Dr. Joachim Deisenhofer for assistance with the THz measurements. C. D. and H.D.Y. acknowledge support from the National Science and Technology Council (Grant Nos. 114-2811-M-110-016 and 114-2112-M-110-019-), Taiwan. $\mu$SR experiment at the ISIS Neutron and Muon Source were supported by a beam-time allocation RB2520432 from the Science and Technology Facilities Council. NPD experiment at ILL, Grenoble, France  were supported by a beam-time allocation at D20 instrument.

\bibliography{ref}

\end{document}


\title{Supplemental Material: Structural and Magnetic Properties of the Quasi-Two-Dimensional Cu-Based Square-Lattice Compound (CsCl)$_2$Cu(VO$_3$)$_2$}
\author{Monika Jawale}
\email{monikajawale12@gmail.com}
\affiliation{Department of Physics, Indian Institute of Technology Bombay, Mumbai 400076, India}
\author{C.Dhanasekhar}
\affiliation{Department of Physics, National Sun Yat-sen University, Kaohsiung 80424, Taiwan}
\author{Prashanta K. Mukharjee}
\affiliation{Experimental Physics VI, Center for Electronic Correlations and Magnetism, University of Augsburg, Augsburg 86159, Germany}
\author{N. Büttgen}
\affiliation{Experimental Physics V, Center for Electronic Correlations and Magnetism, University of Augsburg, Augsburg 86159, Germany}
\author{P. D. Babu}
\affiliation{UGC-DAE Consortium for Scientific Research, Mumbai Centre, BARC Campus, Mumbai 400085, India}
\author{M. C. Rahn}
\affiliation{Experimental Physics VI, Center for Electronic Correlations and Magnetism, University of Augsburg, Augsburg 86159, Germany}
\author{Jörg Sichelschmidt}
\affiliation{Max Planck Institute for Chemical Physics of Solids, 01187 Dresden, Germany}
\author{Kirill Vasin}
\affiliation{Experimental Physics V, Center for Electronic Correlations and Magnetism, University of Augsburg, Augsburg 86159, Germany}
\author{Sagar Mahapatra}
\affiliation{Department of Physics, Indian Institute of Science Education and Research, Pune 411008, India}
\author{Nashra Pistawala}
\affiliation{Department of Physics, Indian Institute of Science Education and Research, Pune 411008, India}
\author{S. Erdmann}
\affiliation{Experimental Physics VI, Center for Electronic Correlations and Magnetism, University of Augsburg, Augsburg 86159, Germany}
\author{C. Ritter}
\affiliation{Institut Laue-Langevin, 71 Avenue des Martyrs, BP 156, F-38042 Grenoble, Cedex 9, France}
\author{Alex Louat}
\affiliation{ISIS Pulsed Neutron and Muon Source, STFC Rutherford Appleton Lab, Harwell Campus, Didcot OX11 0QX, Oxon, England}
\author{P. Gegenwart}
\affiliation{Experimental Physics VI, Center for Electronic Correlations and Magnetism, University of Augsburg, Augsburg 86159, Germany}
\author{H. D. Yang}
\affiliation{Department of Physics, National Sun Yat-sen University, Kaohsiung 80424, Taiwan}
\author{István Kézsmárki}
\affiliation{Experimental Physics V, Center for Electronic Correlations and Magnetism, University of Augsburg, Augsburg 86159, Germany}
\author{A.V. Mahajan} 
\email{mahajan@phy.iitb.ac.in}
\affiliation{Department of Physics, Indian Institute of Technology Bombay, Mumbai 400076, India}

\date{\today}

\maketitle

In this Supplemental Material, we provide additional details of the structural, magnetic, neutron diffraction, and $\mu$SR measurements performed on (CsCl)$_2$Cu(VO$_3$)$_2$ (CCCVO). 

\section{X-ray diffraction and crystal structure}

\begin{figure}[ht]
	\begin{center}
		\includegraphics[width=1\columnwidth]{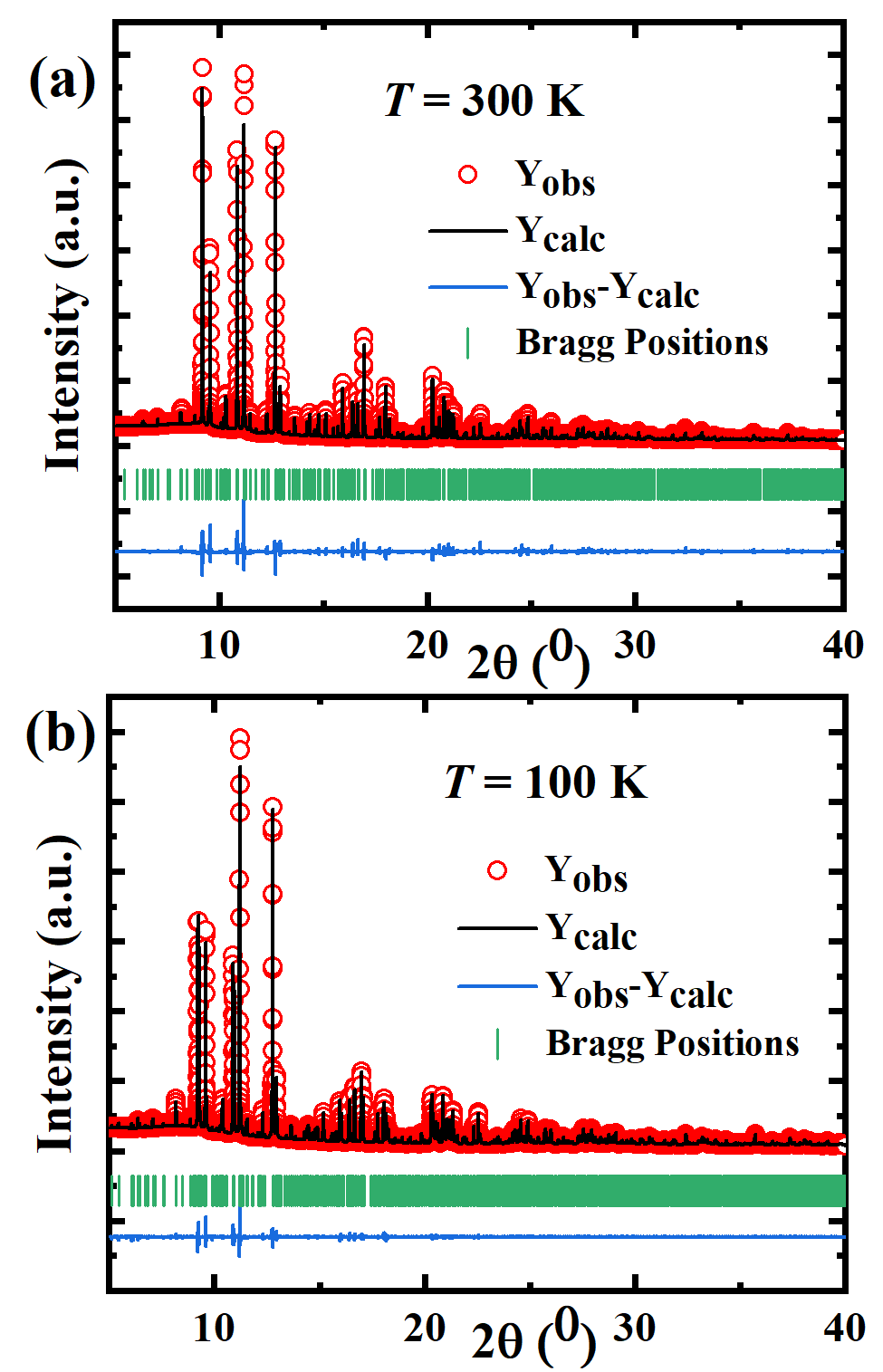}
		\caption{Rietveld refinement of high-resolution Synchrotron powder X-ray diffraction pattern of crushed single crystal of CCCVO ($\lambda = 0.6199$~\AA), (a) $T = 300$~K and (b) $T = 100$~K.}
		\label{SXRD_RF}
	\end{center}
\end{figure}

High-resolution synchrotron powder X-ray diffraction (SXRD) was employed to investigate the temperature-dependent crystal structure of CCCVO. Rietveld refinements of the SXRD data were performed using the \textsc{FullProf} suite. The refined atomic positions at 300~K are listed in Table~\ref{tab:Table1}, and the corresponding Rietveld refinement is shown in Fig.~\ref{SXRD_RF}(a). The Rietveld refinement at 100~K is shown in Fig.~\ref{SXRD_RF}(b), with the refined atomic positions summarized in Table~\ref{tab:Table2}. Above $\sim 140$~K, the structure remains tetragonal, with $a = b$ enforced by symmetry. Below this temperature, a clear splitting between the $a$ and $b$ lattice parameters develops, indicating a tetragonal-to-orthorhombic structural transition into the space group $P2_{1}2_{1}2_{1}$ (No.~19).

\begin{table}[h]
	\centering{}\caption{\label{tab:Table1}Structural Parameters for CCCVO obtained from the Rietveld refinement of powder Synchrotron XRD pattern at 300 K shown in Fig.~\ref{SXRD_RF}(a). Tetragonal crystal structure with space group $P4_12_12$(No. 92), cell parameters $a = b = 7.922(1)$ \AA, $c = 34.714(2)$ \AA, $\alpha = \beta = \gamma = 90^{\circ}$ and refinement parameters are $\chi^{2} \approx 10.81$, $R_{p} \approx 15$\%, $R_{wp} \approx 14.5$\%, $R_{exp} \approx 4.42$\%. }
	\vspace{0.5cm}
	\begin{tabular}{cccccc}
		\hline 
		Atom & Wyckoff position & x & y & z & Occupancy \tabularnewline
		\hline 
		\hline 
		Cs1 & 8b & 0.978 & 0.213 & 0.060 & 1.000 \tabularnewline
		Cs2 & 8b & 0.478 & -0.266 & 0.062 & 1.000 \tabularnewline
		Cu1 & 8b & 0.985 & -0.243 & 0.127 & 1.000 \tabularnewline
		V1  & 8b & 0.971 & -0.277 & 0.027 & 1.000 \tabularnewline
		V2  & 8b & 0.490 & 0.236 & 0.025 & 1.000 \tabularnewline
		Cl1 & 8b & 0.807 & 0.534 & 0.125 & 1.000 \tabularnewline
		Cl2 & 8b & 1.284 & 0.432 & 0.117 & 1.000 \tabularnewline
		O1  & 4a & 0.422 & 0.422 & 0.000 & 0.500 \tabularnewline
		O2  & 8b & 0.661 & 0.161 & -0.004 & 1.000 \tabularnewline
		O3  & 4a & 0.903 & -0.097 & 0.000 & 0.500 \tabularnewline
		O4  & 8b & 1.006 & -0.222 & 0.072 & 1.000 \tabularnewline
		O5  & 8b & 0.559 & 0.286 & 0.069 & 1.000 \tabularnewline
		O6  & 8b & 0.830 & -0.428 & 0.025 & 1.000 \tabularnewline
		O7  & 8b & 0.342 & 0.097 & 0.027 & 1.000 \tabularnewline
		\hline 
	\end{tabular}
\end{table}
\begin{table}[h]
	\centering{}\caption{\label{tab:Table2} Structural Parameters for CCCVO obtained from the Rietveld refinement of powder Synchrotron XRD pattern at 100~K shown in Fig.~\ref{SXRD_RF}(b).  Orthorhombic crystal structure with space group $P2_12_12_1$ (No. 19), cell parameters $a$ = 7.853(1) \AA, $b$ = 7.899(2) \AA, $c$ = 34.713(2) \AA, $\alpha = \beta = \gamma = 90^{\circ}$ and refinement parameters are $\chi^{2} \approx 10.81$, $R_{p} \approx 15$\%, $R_{wp} \approx 14.5$\%, $R_{exp} \approx 4.42$\%.  Oxygen coordinates were not independently refined and were retained from the ISODISTORT-transformed structural model.}
	\vspace{0.5cm}
	\begin{tabular}{cccccc}
		\hline 
		Atom & Wyckoff position & x & y & z & Occupancy \tabularnewline
		\hline 
		\hline 
		Cs11 & 4a & 0.723 & 0.225 & 0.685 & 1.000 \tabularnewline
		Cs12 & 4a & 0.544 & 0.017 & 0.065 & 1.000 \tabularnewline
		Cs21 & 4a & 0.221 & 0.742 & 0.687 & 1.000 \tabularnewline
		Cs22 & 4a & 0.0262 & 0.512 & 0.062 & 1.000 \tabularnewline
		Cu1 & 4a & 0.7375 & 0.7564 & 0.7521 & 1.000 \tabularnewline
		Cu2 & 4a & -0.0117 & 0.0183 & -0.0026 & 1.000 \tabularnewline
		V11  & 4a & 0.713 & 0.733 & 0.6516 & 1.000 \tabularnewline
		V12  & 4a & 0.0359 & 0.0243 & 0.0964 & 1.000 \tabularnewline
		V21  & 4a & 0.2334 & 0.2405 & 0.6504 & 1.000 \tabularnewline
		V22  & 4a & 0.5181 & 0.5017 & 0.1004 & 1.000 \tabularnewline
		Cl11 & 4a & 0.5504 & 0.535 & 0.748 & 1.000 \tabularnewline
		Cl12 & 4a & 0.219 & 0.187 & -0.0022 & 1.000 \tabularnewline
		Cl21 & 4a & 0.035 & 0.429 & 0.7402 & 1.000 \tabularnewline
		Cl22 & 4a & 0.3204 & 0.7263 & 0.007 & 1.000 \tabularnewline
		O11  & 4a & 0.1719 & 0.4219 & 0.625 & 1.000 \tabularnewline  
		O21  & 4a & 0.4109 & 0.1607 & 0.6208 & 1.000 \tabularnewline
		O22  & 4a & 0.5893 & 0.3391 &  0.1292 & 1.000 \tabularnewline
		O31  & 4a & 0.6529 & -0.0971 & 0.625 & 1.000 \tabularnewline
		O41  & 4a & 0.7555 & 0.7778 & 0.6971 & 1.000 \tabularnewline
		O42  & 4a & -0.0278 & -0.0055 & 0.0529 & 1.000 \tabularnewline
		O51  & 4a & 0.309 & 0.2862 &  0.6939 & 1.000 \tabularnewline
		O52  & 4a & 0.4638 & 0.441 & 0.0561 & 1.000 \tabularnewline
		O61  & 4a & 0.5803 & 0.5719 & 0.6496 & 1.000 \tabularnewline
		O62  & 4a &  0.1781 & 0.1697 & 0.1004 & 1.000 \tabularnewline
		O71  & 4a & 0.0922 & 0.0972 & 0.6521 & 1.000 \tabularnewline
		O72  & 4a & 0.6528 & 0.6578 & 0.0979 & 1.000 \tabularnewline
		\hline 
	\end{tabular}
\end{table}

\begin{figure*}[ht]
	\begin{center}
		\includegraphics[width=1.5\columnwidth]{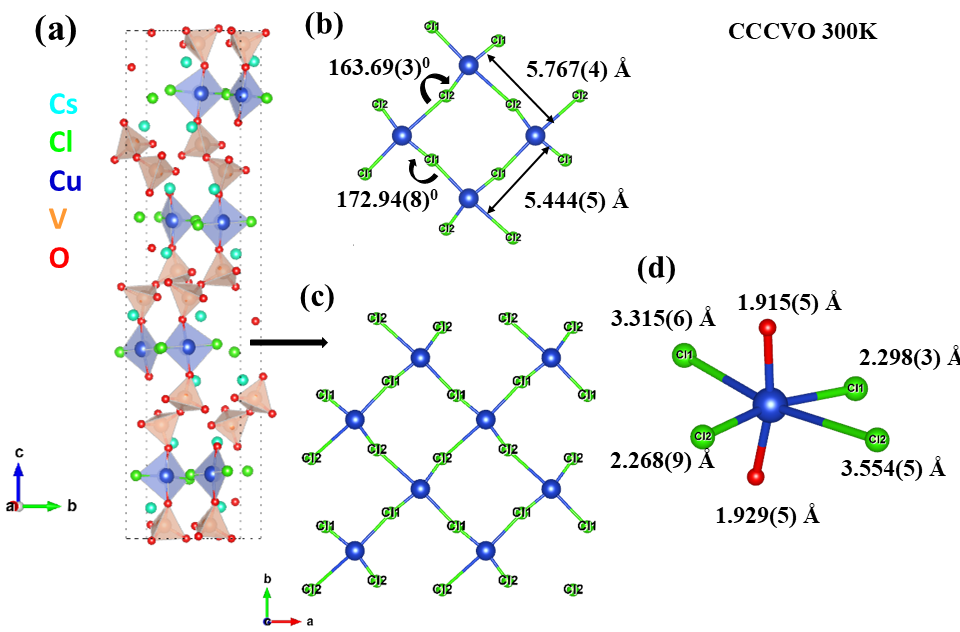}
		\caption{Crystal structure of CCCVO at 300 K. (a) 3D view of the crystal structure along the $a$ axis, showing CuO$_{4}$Cl$_{2}$ octahedra (blue), VO$_{4}$ tetrahedra (orange), and the arrangement of Cs (cyan), Cl (green), and O (red) atoms. (b) Top view of the CuCl$_{4}$ layer with Cu–Cl–Cu bond angles and Cu–Cu distances. (c) CuCl$_{4}$ square-lattice layer viewed along the $c$ axis. (d) Local octahedral environment around Cu, showing Cu–Cl and Cu–O bond lengths.}
		\label{SXRD_300K_CS}
	\end{center}
\end{figure*}

At 300~K [Fig.~\ref{SXRD_300K_CS}(a)], the structure contains a single crystallographically distinct Cu site, two Cl sites, two Cs sites, and two V sites. Each Cu$^{2+}$ ions is octahedrally coordinated by four Cl and two O atoms, with Cu--O bond lengths of approximately 1.92~\AA, forming nearly planar CuCl$_4$ units linked via Cl bridges. The in-plane Cu--Cu distances are 5.767(4)~\AA\ and 5.444(5)~\AA, while the corresponding Cl--Cu--Cl bond angles are 163.69(3)$^{\circ}$ and 172.94(8)$^{\circ}$, indicating relatively small deviations from the ideal square-lattice geometry in the high-temperature phase.

\begin{figure*}[ht]
	\begin{center}
		\includegraphics[width=1.5\columnwidth]{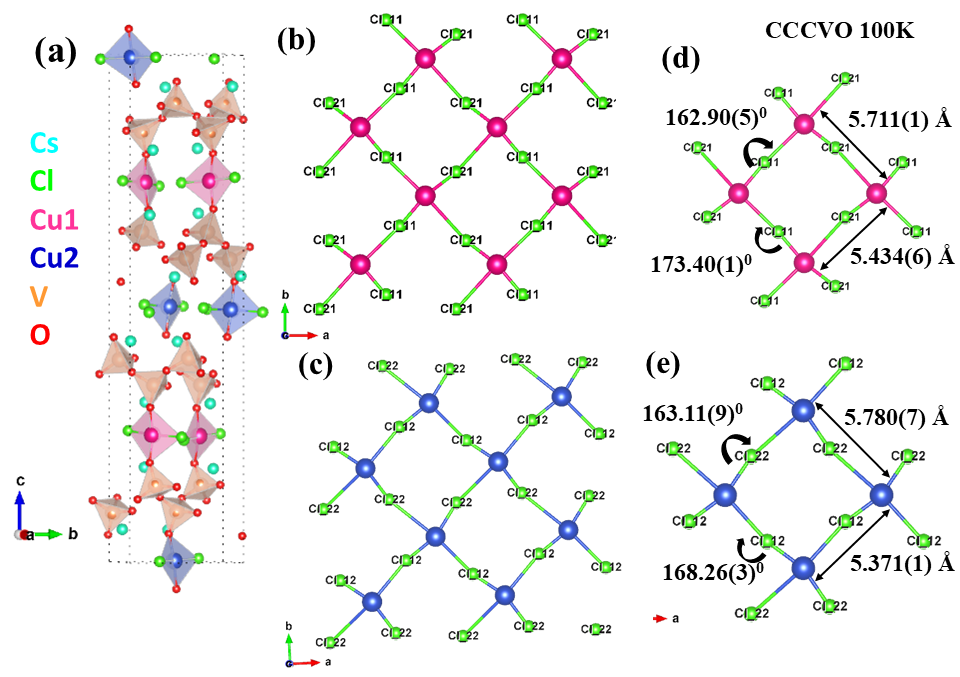}
		\caption{Crystal structure of CCCVO at 100 K. (a) 3D view of the crystal structure along the $a$ axis, showing two distinct Cu sites: Cu1 (pink) and Cu2 (blue), each coordinated by Cl (green) and O (red) atoms, along with VO$_{4}$ tetrahedra (orange) and Cs atoms (cyan). (b) Cu1-based square-lattice layer viewed along the $c$ axis. (c) Cu2-based square-lattice layer viewed along the $c$ axis. (d) Top view of the Cu1Cl$_{2}$ layer with Cu–Cl–Cu bond angles and Cu–Cu distances. (e) Top view of the Cu2Cl$_{2}$ layer with Cu–Cl–Cu bond angles and Cu–Cu distances.}
		\label{SXRD_100K_CS}
	\end{center}
\end{figure*}

Upon cooling below approximately 140~K, the diffraction patterns reveal a structural symmetry reduction. The structure at 100~K [Fig.~\ref{SXRD_100K_CS}(a)] is described by the orthorhombic space group $P2_12_12_1$, obtained through a symmetry-mode transformation of the refined tetragonal structure using ISODISTORT~\cite{ISODISTORT}.  The low-temperature  structure exhibits site splitting, resulting in two inequivalent Cu sites (Cu1 and Cu2), four distinct Cl sites, and four inequivalent Cs and V sites. As illustrated in Figs.~\ref{SXRD_100K_CS}(b)--\ref{SXRD_100K_CS}(e), the CuCl$_4$ layers undergo layer-dependent distortions. The Cu1 layer exhibits Cu--Cu distances of 5.711(1)~\AA\ and 5.434(6)~\AA\ with Cl--Cu--Cl bond angles of 162.90(5)$^{\circ}$ and 173.40(1)$^{\circ}$, whereas the Cu2 layer shows Cu--Cu separations of 5.780(7)~\AA\ and 5.371(1)~\AA\ and Cl--Cu--Cl angles of 163.11(9)$^{\circ}$ and 168.26(3)$^{\circ}$.

The orthorhombic distortion therefore modifies the local geometry of the CuCl$_4$ layers, producing two inequivalent Cu environments with distinct in-plane geometries. These structural changes introduce differences in the Cu--Cl--Cu superexchange pathways and may influence the magnetic interactions in CCCVO


\section{THz spectroscopy}
\label{sec:THz}

Temperature-dependent phonon absorption spectra were measured by time-domain THz spectroscopy on plane-parallel single crystals of CCCVO using a Toptica TeraFlash spectrometer. The absorption coefficient was calculated from the measured transmittance according to
\begin{equation}
	\alpha(\nu)\approx -\frac{\ln[T(\nu)]}{d},
\end{equation}
where $T(\nu)$ is the frequency-dependent transmittance and $d=0.2$~mm is the sample thickness.

\begin{figure}[t]
	\centering
	\includegraphics[width=1\linewidth]{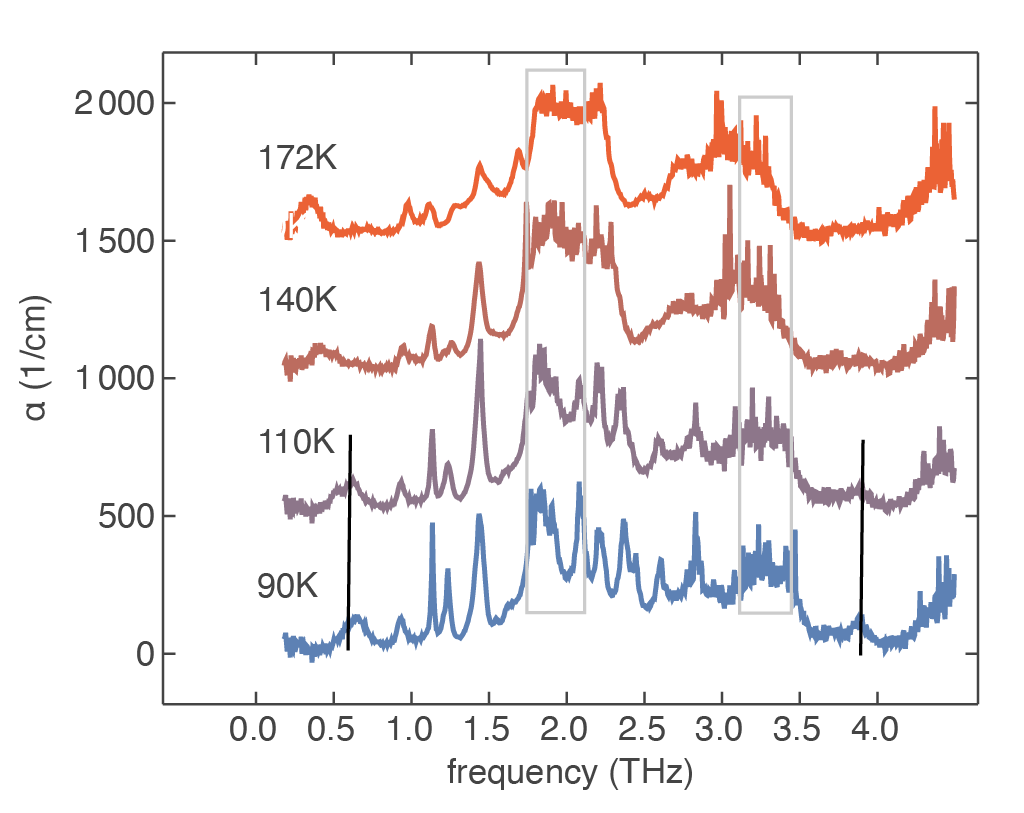}
	\caption{Temperature-dependent THz absorption spectra of CCCVO measured at 90, 110, 140, and 172 K. Spectra measured at different temperatures are offset vertically by 500~cm$^{-1}$ for clarity. The sharp peaks are soft phonon modes, not exhibiting any magnetic field dependence up to 7 T (not shown here). Vertical black lines highlight two new modes emerging below 140 K. In certain spectral ranges, shown by grey dashed frames, the absorption was too strong to resolve individual phonon modes.  }
	\label{fig:THz}
\end{figure}

Figure~\ref{fig:THz} shows the THz absorption spectra measured at 172, 140, 110, and 90~K. At high temperature, the spectrum is dominated by two strong and broad absorption bands centered near 2.0 and 3.0~THz. In these spectral regions, the absorption is sufficiently strong that the transmission is too low to reliably resolve individual phonon modes. Upon cooling, the broad absorption features progressively resolve into multiple sharper phonon modes, accompanied by a reduction in their linewidths.

Two additional phonon modes, highlighted by the vertical black lines in Fig.~\ref{fig:THz}, emerge below approximately 140~K. Their appearance coincides with the tetragonal-to-orthorhombic structural transition identified by synchrotron x-ray diffraction and is consistent with the lowering of the lattice symmetry. The reduced symmetry can lift phonon degeneracies and modify the spectrum of infrared-active lattice vibrations. Several weaker features also exhibit continuous frequency softening or hardening upon cooling, while no abrupt changes are observed over the investigated temperature range.

The observed phonon modes show no measurable magnetic-field dependence up to 7~T. This field independence further indicates that the observed THz features are not appreciably affected by magnetic-field-induced excitations. Overall, the temperature evolution of the THz spectra provides complementary evidence for the structural symmetry lowering observed by synchrotron x-ray diffraction.
\section{SEM--EDS analysis}

The chemical composition of the as-grown single crystals of (CsCl)$_2$Cu(VO$_3$)$_2$ (CCCVO) was examined using scanning electron microscopy (SEM) equipped with energy-dispersive X-ray spectroscopy (EDS). SEM images were acquired in in-lens mode with an accelerating voltage of 20~kV on several representative single crystals.

\begin{figure}[ht]
	\centering
	\includegraphics[width=0.6\columnwidth]{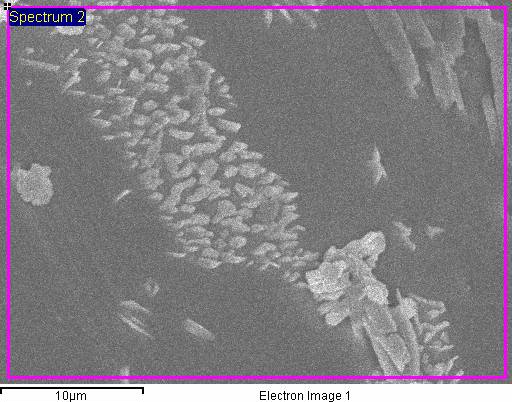}
	\caption{(a) SEM image of a representative CCCVO single crystal acquired in in-lens mode at an accelerating voltage of 20~kV. The marked region indicates the area used for the EDS analysis. (b) Corresponding EDS spectrum confirming the presence of Cs, Cu, V, Cl, and O without detectable impurity elements.}
	\label{eds}
\end{figure}

Figure~\ref{eds} shows a representative SEM image of a CCCVO single crystal together with the region selected for the EDS analysis. All constituent elements expected from the nominal composition, namely Cs, Cu, V, Cl, and O, are clearly observed in the spectrum. No additional impurity-related peaks are detected within the sensitivity of the measurement, indicating the high chemical purity of the crystals.

The quantitative elemental analysis obtained from the EDS measurements is summarized in Table~\ref{tab:eds}. Although EDS provides only semi-quantitative information, the observed elemental composition is broadly consistent with the nominal chemical formula of CCCVO. Deviations from the nominal atomic percentages, particularly for oxygen and copper, are expected due to the limited sensitivity of EDS to light elements, matrix effects, and uncertainties associated with quantifying overlapping X-ray signals. Within the experimental uncertainty of the technique, the measured composition supports the expected stoichiometry of CCCVO.

\begin{table}[h]
	\caption{Comparison between the nominal atomic composition and EDS results for CCCVO.}
	\label{tab:eds}
	\begin{tabular}{ccc}
		\hline
		Element & Nominal At.\% & EDS At.\% \\
		\hline
		O  & 46.15 & 35.53 \\
		Cl & 15.38 & 20.74 \\
		V  & 15.38 & 12.31 \\
		Cu & 7.69  & 15.82 \\
		Cs & 15.38 & 15.60 \\
		\hline
	\end{tabular}
\end{table}

\section{Magnetization}

\begin{figure}[ht]
	\begin{center}
		\includegraphics[width=1\columnwidth]{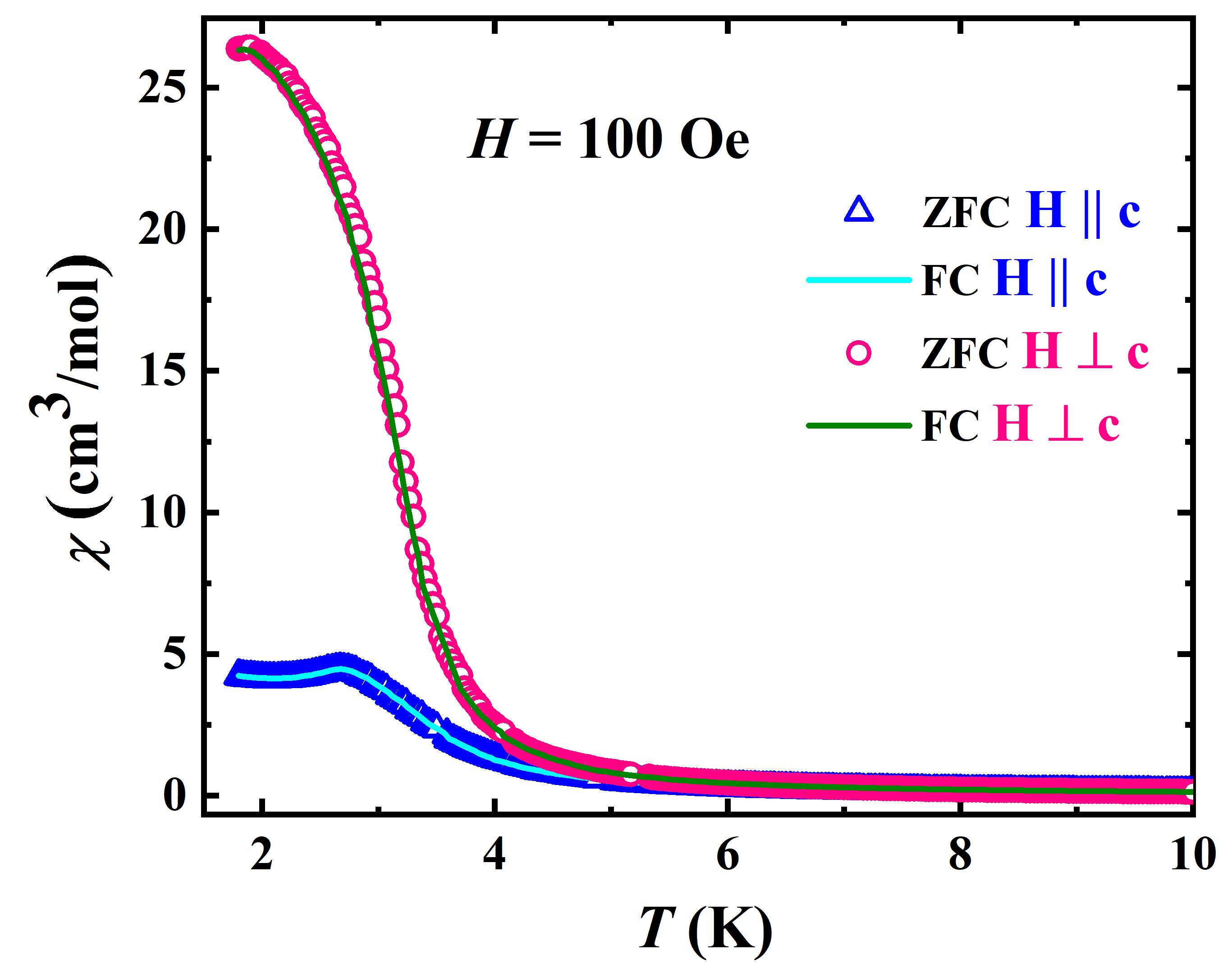}
		\caption{Temperature dependence of the magnetic susceptibility $\chi(T)$ of CCCVO measured under an applied magnetic field of $H=100$~Oe. ZFC and FC susceptibilities are shown for $H\parallel c$ and $H\perp c$. The data reveal a clear low-temperature anomaly near $T_{N1}\approx2.8$~K, with a stronger susceptibility response for $H\perp c$.} 
		\label{MT_100}
	\end{center}
\end{figure}

Figure~\ref{MT_100}(a) and (b) show the temperature dependence of the magnetic susceptibility, $\chi(T)$, measured under an applied magnetic field of $H = 100$~Oe for $H \parallel c$ and $H \perp c$, down to temperature 1.8/~K respectively. No bifurcation between the zero-field-cooled (ZFC) and field-cooled (FC) susceptibilities is observed for either field orientation, indicating the absence of spin freezing or spin-glass-like behavior. Figure~\ref{MT_100}(c) compares the ZFC susceptibility measured at $H = 100$~Oe for $H \parallel c$ and $H \perp c$, highlighting the pronounced magnetic anisotropy of the compound.

The high-temperature magnetic susceptibility of CCCVO was fitted to the Curie–Weiss law over 100–300 K of 10~kOe data,
\[
\chi(T) = \chi_0 + \frac{(g\mu_B)^2 S(S+1)}{3k_B (T - \theta_{CW})},
\]
where $\chi_0$ is the temperature-independent susceptibility, $g$ is the Landé $g$-factor, $\mu_B$ is the Bohr magneton, $S$ is the spin quantum number ($S = \tfrac{1}{2}$ for Cu$^{2+}$), and $\theta_{CW}$ is the Curie--Weiss temperature. The extracted parameters are summarized in Table~\ref{tab: table3}. The effective magnetic moments are close to the expected value for Cu$^{2+}$ (1.73~$\mu_B$/Cu), while the small anisotropy in the fitted $g$ factors is consistent with the distorted local coordination environment.

\begin{table}[ht]
	\caption{Magnetic parameters obtained from Curie--Weiss fits to the high-temperature susceptibility of single-crystal (CsCl)$_2$Cu(VO$_3$)$_2$.}
	\label{tab: table3}
	\centering
	\begin{tabular}{c c c c c}
		\toprule
		Field direction & $\chi_0$ (cm$^{3}$/mol) & $\theta_{CW}$ (K) & $g$ & $\mu_{\mathrm{eff}}$ ($\mu_B$/Cu) \\
		\midrule
		$H \perp c$ & $-1.14 \times 10^{-4}$ & 7.6 & 2.14 & 1.86 \\
		$H \parallel c$ & $-2.26 \times 10^{-4}$ & 7.8 & 2.08 & 1.80 \\
		Powder average & -- & 7.7 & 2.12 & 1.84 \\
		\bottomrule
	\end{tabular}
\end{table}

The powder-averaged susceptibility was calculated as$
\chi_{\mathrm{powder}} = \tfrac{1}{3}\chi_{\parallel c} + \tfrac{2}{3}\chi_{\perp c}.$ The core diamagnetic susceptibility was estimated from Pascal's constants, yielding $\chi_{\mathrm{dia}} = -1.57 \times 10^{-4}$~cm$^{3}$/mol~\cite{Bain2008}. The Van Vleck susceptibility was obtained by subtracting $\chi_{\mathrm{dia}}$ from $\chi_0$, yielding $\chi_{VV} \simeq 0.43 \times 10^{-4}$~cm$^{3}$/mol for $H \perp c$ and $\chi_{VV} \simeq -0.70 \times 10^{-4}$~cm$^{3}$/mol for $H \parallel c$. The apparent negative value for $H \parallel c$ likely reflects uncertainties in the extraction of the small temperature-independent contribution $\chi_0$, since the susceptibility does not fully reach the asymptotic high-temperature Curie--Weiss regime within the experimentally accessible temperature range.

\section{Heat Capacity}
At higher temperatures, the heat capacity is dominated by lattice (phonon) contributions. The Debye and Einstein contributions are given by

\begin{equation}
	C_{\mathrm{Debye}}(T) = C_{\mathrm{D}} \left[9R\left(\frac{T}{\theta_{\mathrm{D}}}\right)^{3}\int_0^{x_{\mathrm{D}}} \frac{x^{4} e^{x}}{(e^{x} - 1)^2} \, dx \right], 
	\label{eq:Debye}
\end{equation}

\begin{equation}
	C_{\mathrm{Einstein}}(T) = \sum_{j=1}^3 C_{\mathrm{E}_j} \left[3R \left(\frac{\theta_{\mathrm{E}_j}}{T}\right)^2 \frac{e^{\frac{\theta_{\mathrm{E}_j}}{T}}}{\left(e^{\frac{\theta_{\mathrm{E}_j}}{T}} - 1 \right)^2} \right],
	\label{eq:Einstein}
\end{equation}

where $\theta_{\mathrm{D}}$ and $\theta_{\mathrm{E}_j}$ ($j=1,2,3$) are the Debye and Einstein temperatures, respectively, $C_{\mathrm{D}}$ and $C_{\mathrm{E}_j}$ are the weight factors corresponding to acoustic and optical phonon modes, $R$ is the universal gas constant, and $x_{\mathrm{D}} = \theta_{\mathrm{D}}/T$. The weight factors were obtained in the ratio
$C_{\mathrm{D}} : C_{\mathrm{E_1}} : C_{\mathrm{E_2}} : C_{\mathrm{E_3}} = 1 : 4 : 3 : 5,$ which satisfy the condition that the ratio of $C_{\mathrm{D}}$ to $\sum C_{\mathrm{E}_j}$ equals $1 : (n-1)$, where $n=13$ is the total number of atoms per formula unit of CCCVO. The fitting yields a Debye temperature $\theta_{\mathrm{D}} = 69(1)$~K and Einstein temperatures $\theta_{\mathrm{E}_1} = 174(5)$~K, $\theta_{\mathrm{E}_2} = 75(2)$~K, and $\theta_{\mathrm{E}_3} = 429(13)$~K. The resulting lattice contribution was extrapolated down to the lowest temperatures and subtracted from the total heat capacity to obtain the magnetic contribution $C_{\mathrm{m}}(T)$. 
\section{Nuclear Magnetic Resonance}

\begin{figure}[ht]
	\centering
	\includegraphics[width=1\columnwidth]{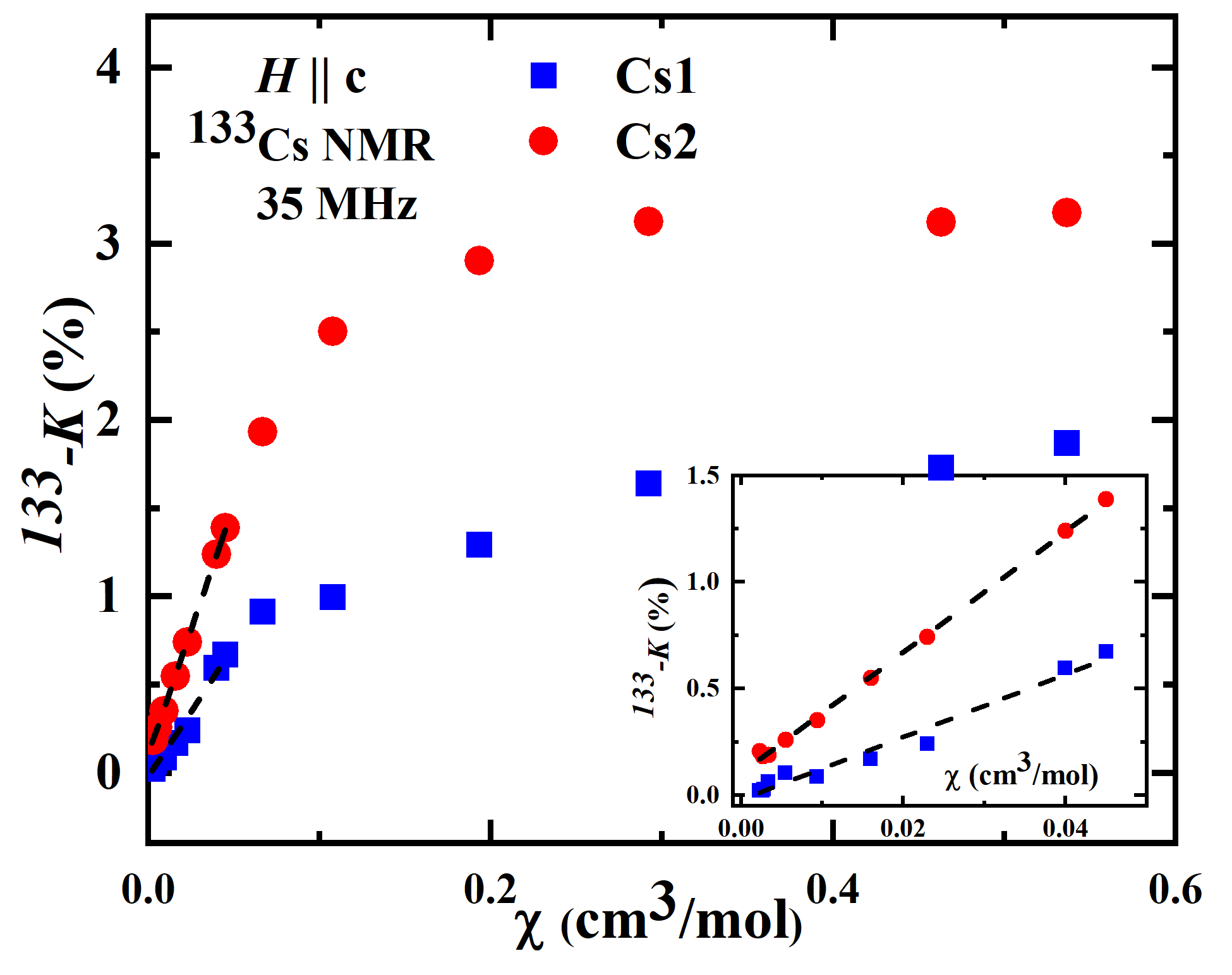}
	\captionsetup{width=0.9\linewidth}
	\caption{Clogston--Jaccarino plots of the $^{133}$Cs NMR shift $K(T)$ as a function of the bulk magnetic susceptibility $\chi(T)$ for the two inequivalent Cs sites in CCCVO. The dashed lines represent linear fits over the temperature range 16--170 K. The inset shows an enlarged view of the linear region.}
	\label{SM_nmr1}
\end{figure}

\paragraph{Clogston--Jaccarino analysis:} 
The hyperfine coupling constants between the $^{133}$Cs nuclei and the Cu$^{2+}$ electronic spins were determined using the Clogston--Jaccarino relation,
\begin{equation}
	K(T) = K_0 + \frac{A_{\mathrm{hf}}}{N_A \mu_B} \, \chi(T),
	\label{eq:clogston}
\end{equation}
where $K_0$ is the temperature-independent orbital shift, $A_{\mathrm{hf}}$ is the hyperfine coupling constant, $N_A$ is Avogadro's number, and $\mu_B$ is the Bohr magneton. Fig.~\ref{SM_nmr1} shows the Clogston--Jaccarino plots for the two crystallographically inequivalent Cs sites. The approximately linear relationship between $K(T)$ and $\chi(T)$ over 16--170 K was fitted to extract $A_{\mathrm{hf}}=-0.82(5)$ and $-1.58(2)$ kOe/$\mu_B$ for Cs1 and Cs2, respectively. The corresponding orbital shifts are $K_0=0.022(18)\%$ and $-0.103(8)\%$. The negative hyperfine coupling constants indicate that the hyperfine fields at the Cs nuclei are antiparallel to the Cu$^{2+}$ moments. Their different magnitudes reflect inequivalent transferred-hyperfine coupling pathways. Below approximately 16 K, deviations from the high-temperature $K$--$\chi$ relation develop, signaling the onset of short-range magnetic correlations.

\begin{figure}[ht]
	\centering
	\includegraphics[width=1\columnwidth]{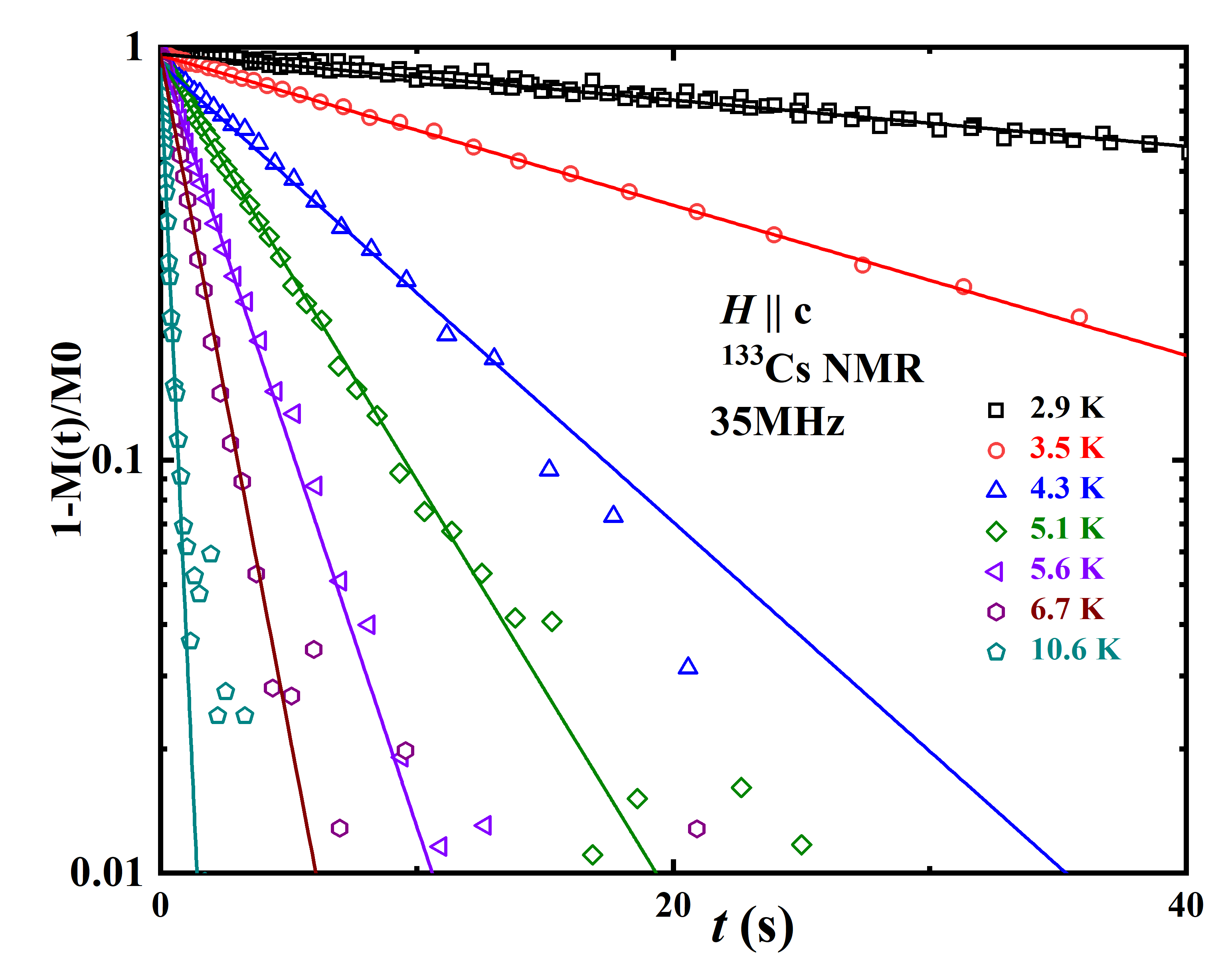}
	\captionsetup{width=0.9\linewidth}
	\caption{Representative saturation-recovery curves of the longitudinal nuclear magnetization for the $^{133}$Cs central transition measured at 35 MHz with $H\parallel c$ at selected temperatures. The solid lines represent fits using a single-exponential relaxation function, demonstrating the approximately homogeneous spin--lattice relaxation at the Cs1 site.}
	\label{SM_nmr2}
\end{figure}

\paragraph{Spin--lattice relaxation recovery:}
The $^{133}$Cs spin--lattice relaxation rate, $1/T_1$, was obtained from saturation-recovery measurements. The recovery of the longitudinal nuclear magnetization was fitted using a single-exponential function,
\begin{equation}
	1 - \frac{M(t)}{M(\infty)} = A \exp(-t/T_1),
	\label{eq:T1_recovery}
\end{equation}
where $M(\infty)$ is the equilibrium nuclear magnetization and $A$ is a fitting constant. Fig.~\ref{SM_nmr2} shows representative recovery curves measured at 35 MHz with $H\parallel c$ at selected temperatures, together with the corresponding single-exponential fits. The recovery curves are well described by this function throughout the measured temperature range, including at the lowest temperatures, indicating a relatively homogeneous relaxation environment at the Cs1 site.

\begin{figure*}
	\begin{center}
		\includegraphics[width=1.5\columnwidth]{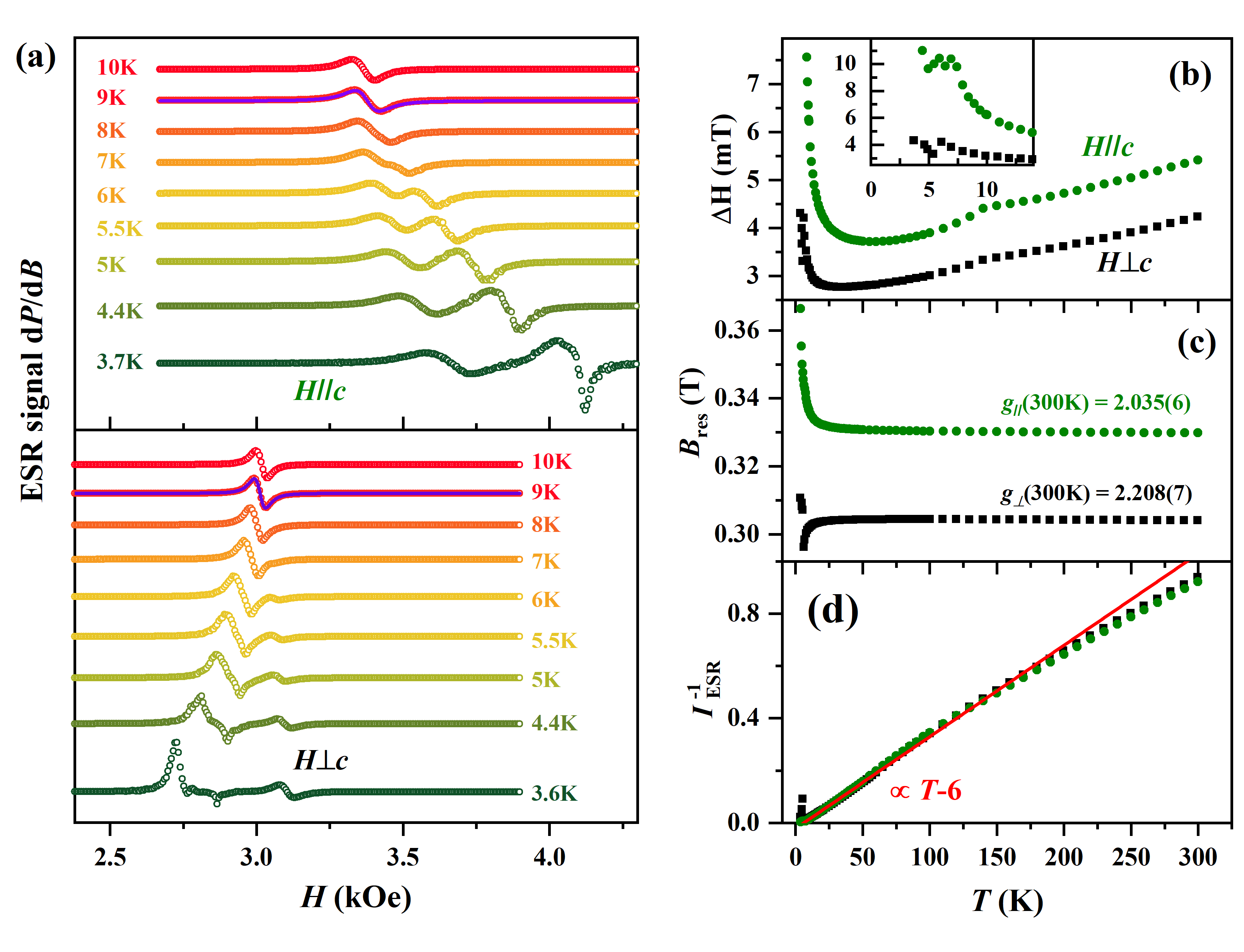}
		\caption{ESR X-band results on a single crystal of CCCVO.
			(a) Temperature-dependent ESR spectra $dP/dB$ recorded for $H \parallel c$ (top) and $H \perp c$ (bottom). The solid purple lines represent Lorentzian fits to the ESR signals.
			(b) Temperature dependence of the ESR linewidth $\Delta H$ for both field orientations.
			(c) Resonance field $B_{\mathrm{res}}(T)$, yielding anisotropic $g$-factors $g_{\parallel}(300\,\mathrm{K}) = 2.035(6)$ and $g_{\perp}(300\,\mathrm{K}) = 2.208(7)$.
			(d) Inverse ESR intensity $I_{\mathrm{ESR}}^{-1}$ as a function of temperature, With a Curie-Weiss fit.}
		\label{ESR}
	\end{center}
\end{figure*}
\section{Electron Spin Resonance}
\label{esr}
Electron spin resonance (ESR) measurements were carried out to probe the spin dynamics, magnetic anisotropy, and the development of magnetic correlations in single crystals of CCCVO.

Figure~\ref{ESR}(a) shows the temperature evolution of the derivative ESR spectra ($dP/dB$) measured with the magnetic field applied parallel ($H \parallel c$) and perpendicular ($H \perp c$) to the crystallographic $c$ axis. At high temperatures ($T \gtrsim 10$~K), the spectra are well described by a single symmetric Lorentzian line, characteristic of the paramagnetic state. Upon cooling below $\sim 8$~K, the ESR line broadens markedly and develops increasing asymmetry, indicating the growth of short-range magnetic correlations and enhanced internal magnetic fields. This temperature scale coincides with the onset of the broad magnetic heat-capacity feature and the suppression of the NMR spin--lattice relaxation rate $1/T_1$, providing consistent evidence for the development of low-energy magnetic correlations well above the onset of long-range order.

The temperature dependence of the ESR linewidth $\Delta H$, shown in Fig.~\ref{ESR}(b), exhibits an increase upon cooling toward the magnetic ordering regime, reflecting critical slowing down of spin fluctuations. In addition, a broad anomaly centered around $\sim 150$~K is observed in $\Delta H(T)$. This feature may be associated with changes in the local crystal field accompanying the tetragonal-to-orthorhombic structural transition identified by synchrotron x-ray diffraction. The resonance field $B_{\mathrm{res}}$, displayed in Fig.~\ref{ESR}(c), remains nearly temperature independent at high temperatures but shows a small shift below $\sim 10$~K, consistent with the development of internal magnetic fields. From the resonance positions at room temperature, anisotropic $g$-factors are extracted as $g_{\parallel} = 2.035(6)$ and $g_{\perp} = 2.208(7)$. The observed $g$-factor anisotropy reflects the anisotropic crystal field of the elongated CuO$*2$Cl$*4$ octahedra. The relation $g*{\perp} > g*{\parallel}$ is consistent with a tetragonally elongated Cu$^{2+}$ environment with the magnetically active $d_{x^2-y^2}$ orbital lying in the CuCl$_4$ plane.

The ESR intensity $I_{\mathrm{ESR}}$, is proportional to the spin susceptibility, follows Curie--Weiss-like behavior~\cite{Abragam1970}. As shown in Fig.~\ref{ESR}(d), the inverse intensity $I_{\mathrm{ESR}}^{-1}$ varies linearly with temperature. A linear fit yields a positive Curie--Weiss temperature $\theta \simeq 6$~K, indicating dominant ferromagnetic interactions. This value is in good agreement with the Curie--Weiss temperature obtained from bulk magnetic susceptibility measurements, further confirming the presence of predominant ferromagnetic correlations in CCCVO.


\section{Neutron powder diffraction}

\begin{figure}[ht]
	\centering
	\includegraphics[width=1\columnwidth]{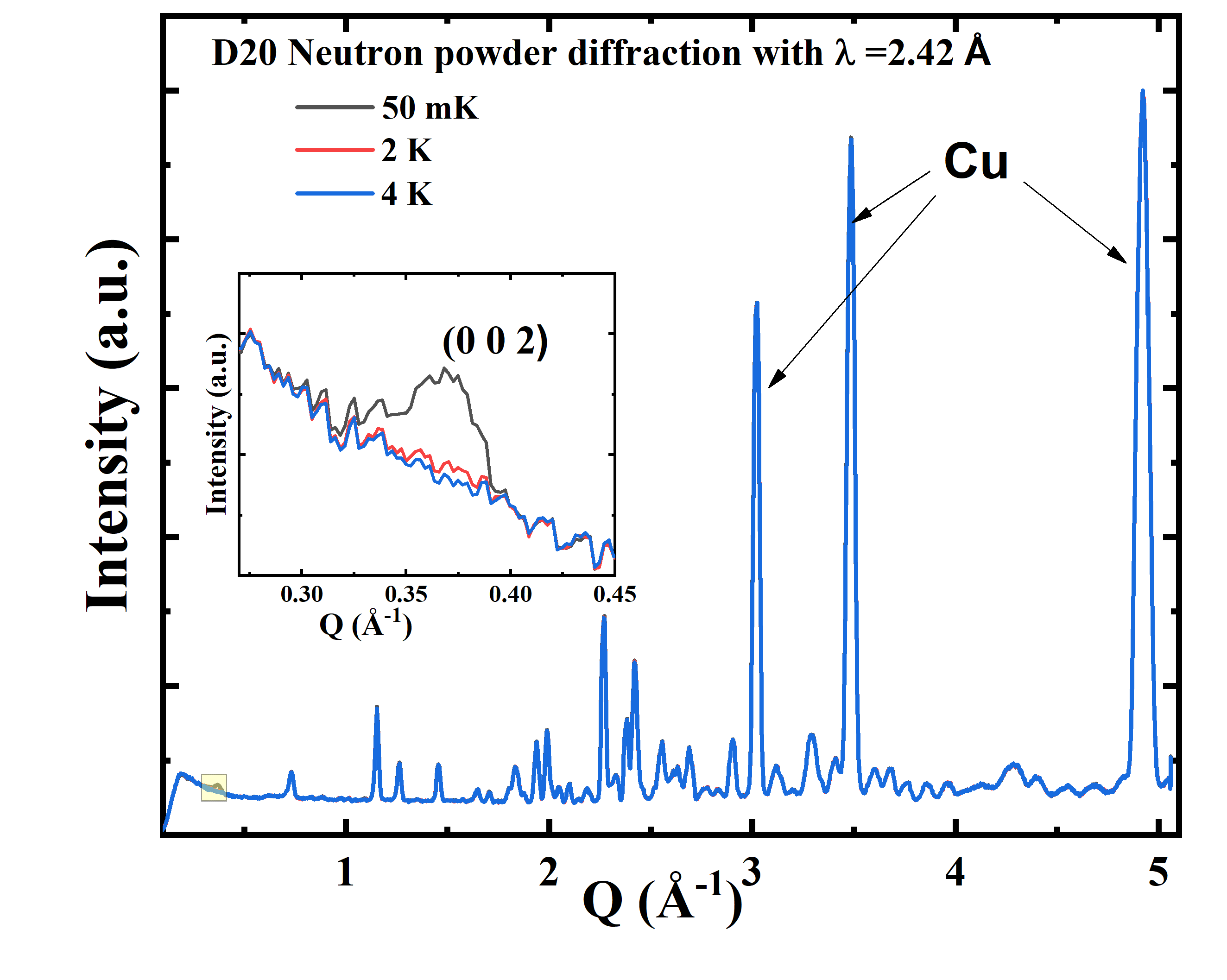}
	\captionsetup{width=0.9\linewidth}
	\caption{NPD patterns of CCCVO measured at selected temperatures of 4~K, 2~K, and 50~mK on the D20 diffractometer ($\lambda = 2.42$~\AA). The inset highlights the low-angle region containing the magnetic $(002)$ reflection. Stars denote reflections originating from the sample insert (sample holder), and the expected positions of the Cu nuclear Bragg peaks are indicated for clarity.
	}
	\label{f_n1}
\end{figure}

Neutron powder diffraction (NPD) measurements were performed on a powder sample of CCCVO prepared by crushing several single crystals, with a total mass of approximately 1.2~g. Diffraction patterns were collected at 4~K, 2~K, and 50~mK on the D20 diffractometer at the Institut Laue--Langevin using a neutron wavelength of $\lambda = 2.42$~\AA, as shown in Fig.~\ref{f_n1}. The base temperature of 50~mK was achieved using a dilution refrigerator insert. 

High-statistics neutron powder diffraction data were collected at 50~mK, 2~K, and 4~K, with a counting time of 6.5~h at each temperature. The temperature dependence of the magnetic scattering was investigated between 100~mK and 1.4~K using a counting time of 30~min at each temperature. Measurements between 1.5 and 1.9~K were collected for 45~min at each temperature, while measurements at 2.0 and 2.1~K were collected for 75~min at each temperature. An extended measurement at 2.2~K was performed for 2~h.
The 4~K dataset was used as the reference pattern for extracting the magnetic scattering at lower temperatures. The neutron powder diffraction pattern collected at 4~K was analyzed using the orthorhombic space group $P2_12_12_1$. The refined lattice parameters are $a = 7.8478(13)$~\AA, $b = 7.9049(12)$~\AA, and $c = 34.7842(44)$~\AA. The refinement yields $R_p = 12.9\%$, $R_{wp} = 14.7\%$, and $R_{\mathrm{exp}} = 0.50\%$ and the agreement factors $R_{\mathrm{Bragg}} = 8.53$ and $R_F = 4.49$. This refinement provides the nuclear reference pattern for comparison with the low-temperature diffraction data and subsequent analysis of the magnetic scattering.

\begin{figure}[ht]
	\centering
	\includegraphics[width=1\columnwidth]{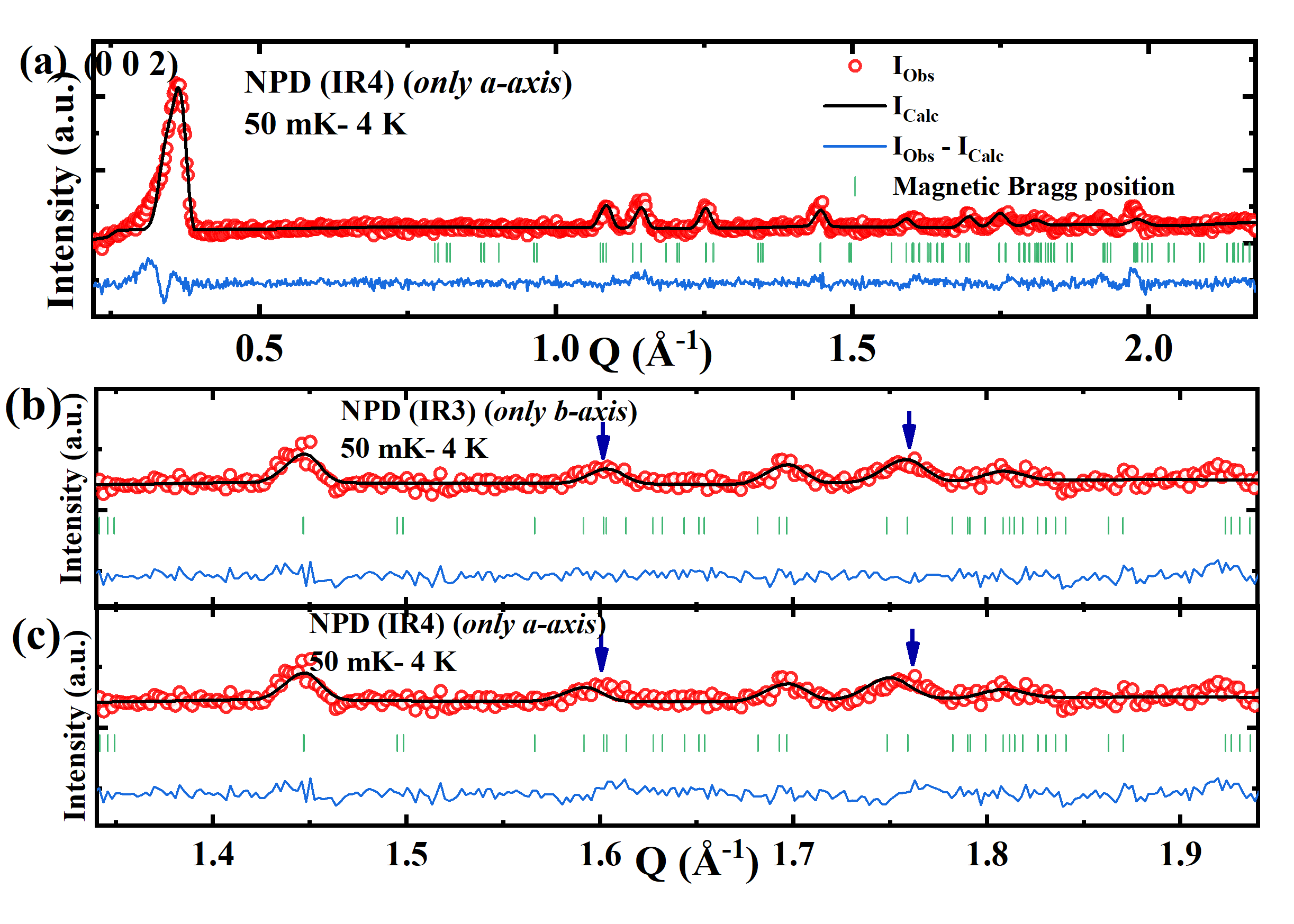}
	\captionsetup{width=0.9\linewidth}
	\caption{Comparison of the magnetic refinements of the (50,/mK - 4,/K) NPD difference pattern using (a,c) the IR4 model (Cu moments along the (a) axis) and (b) the IR3 model (Cu moments along the (b) axis). Red open circles, black lines, blue lines, and green ticks represent the observed intensities, calculated profiles, difference curves, and magnetic Bragg positions, respectively. Blue arrows highlight weak magnetic reflections around (2$\theta \approx 36^\circ$) and (39.6$^\circ$), which are better reproduced by the IR3 model.}
	\label{npd_sm2}
\end{figure}

To distinguish between the two symmetry-allowed magnetic structures, we compare the refinements for Cu moments oriented along the crystallographic \(b\) axis (IR3) and \(a\) axis (IR4), as shown in Fig.~\ref{npd_sm2}. Both models provide a satisfactory description of the magnetic NPD data and yield essentially identical ordered Cu moments $0.8227(49)\,\mu_B/\mathrm{Cu}$ for IR3 and $0.8222(50)\,\mu_B/\mathrm{Cu}$ for IR4. However, IR3 gives a slightly better overall refinement, with \(R_{\mathrm{Mag}}=12.5\%\), \(R_p=3.02\%\), \(R_{wp}=4.11\%\), and \(\chi^2=4.13\), compared with \(R_{\mathrm{Mag}}=13.4\%\), \(R_p=3.12\%\), \(R_{wp}=4.23\%\), and \(\chi^2=4.36\) for IR4. In particular, the weak magnetic reflections near Q $\simeq 1.6\,\AA^-1$ and $1.76\,\AA^-1$ are better reproduced by IR3, providing further support for the model with Cu moments preferentially oriented along the crystallographic \(b\) axis.

\begin{table}[ht]
	\centering
	\caption{Basis vectors of the irreducible representations IR3 and IR4 for the four Cu positions in CCCVO, obtained for the propagation vector ($\mathbf{k}=(0,0,0)$). The IR3 and IR4 models considered here correspond to ($\Psi_2$) (moments along (b)) and ($\Psi_1$) (moments along (a)), respectively.}
	\label{tab:BasIreps}
	\renewcommand{\arraystretch}{1.15}
	\begin{tabular}{cccccc}
		\hline\hline
		IR & Basis Vector & Atom 1 & Atom 2 &Atom 3 & Atom 4 \\
		\hline
		\multirow{3}{*}{IR3}
		& $\Psi_1$ & $(1,0,0)$ & $(1,0,0)$ & $(-1,0,0)$ & $(-1,0,0)$ \\
		& $\Psi_2$ & $(0,1,0)$ & $(0,1,0)$ & $(0,1,0)$ & $(0,1,0)$ \\
		& $\Psi_3$ & $(0,0,1)$ & $(0,0,-1)$ & $(0,0,-1)$ & $(0,0,1)$ \\
		\hline
		\multirow{3}{*}{IR4}
		& $\Psi_1$ & $(1,0,0)$ & $(1,0,0)$ & $(1,0,0)$ & $(1,0,0)$ \\
		& $\Psi_2$ & $(0,1,0)$ & $(0,1,0)$ & $(0,-1,0)$ & $(0,-1,0)$ \\
		& $\Psi_3$ & $(0,0,1)$ & $(0,0,-1)$ & $(0,0,1)$ & $(0,0,-1)$ \\
		\hline\hline
	\end{tabular}
\end{table}

The four Cu positions listed in Table~\ref{tab:BasIreps} correspond to the two crystallographically inequivalent Cu sites (Cu1 and Cu2) and their respective symmetry-equivalent positions generated by the orthorhombic space group (P2$_1$2$_1$2$_1$). The basis-vector components describe the relative orientations of the magnetic moments at these four positions for each irreducible representation.

\subsection{Order-Parameter Analysis}

The temperature dependence of the ordered magnetic moment was described using a critical power-law order-parameter function convoluted with a distribution of local transition temperatures,

\begin{equation}
	M(T)=
	S\int dT_c\,P(T_c)
	(T_c-T)^{\beta}\Theta(T_c-T)+B,
	\label{eq:order_parameter}
\end{equation}

where $S$ is a scale factor, $B$ is a temperature-independent background, $\beta$ is an effective critical exponent, and $\Theta(T_c-T)$ is the Heaviside step function. The distribution of local transition temperatures $P(T_c)$ was modeled by a normalized Lorentzian,

\begin{equation}
	P(T_c)=
	\frac{1}{\mathcal{N}}
	\frac{1}{
		1+\left(\dfrac{T_c-T_0}{\Delta T_c}\right)^2},
	\qquad
	\int P(T_c)\,dT_c=1,
	\label{eq:lorentzian}
\end{equation}

where $T_0$ denotes the center of the distribution, $\Delta T_c$ its width, and $\mathcal{N}$ the normalization constant. The convolution accounts phenomenologically for a distribution of local transition temperatures and the resulting rounding of the order-parameter evolution.

This convolution accounts for rounding effects arising from a finite distribution of local ordering temperatures. Here, $\beta$ is an effective critical exponent. The Heaviside step function $\Theta(T_c - T)$ ensures that the order-parameter contribution from a given region vanishes above its local ordering temperature $T_c$, consistent with the disappearance of long-range magnetic order in the paramagnetic phase. The fitting was performed using custom Python routines.
\begin{figure}[ht]
	\centering
	\includegraphics[width=1\columnwidth]{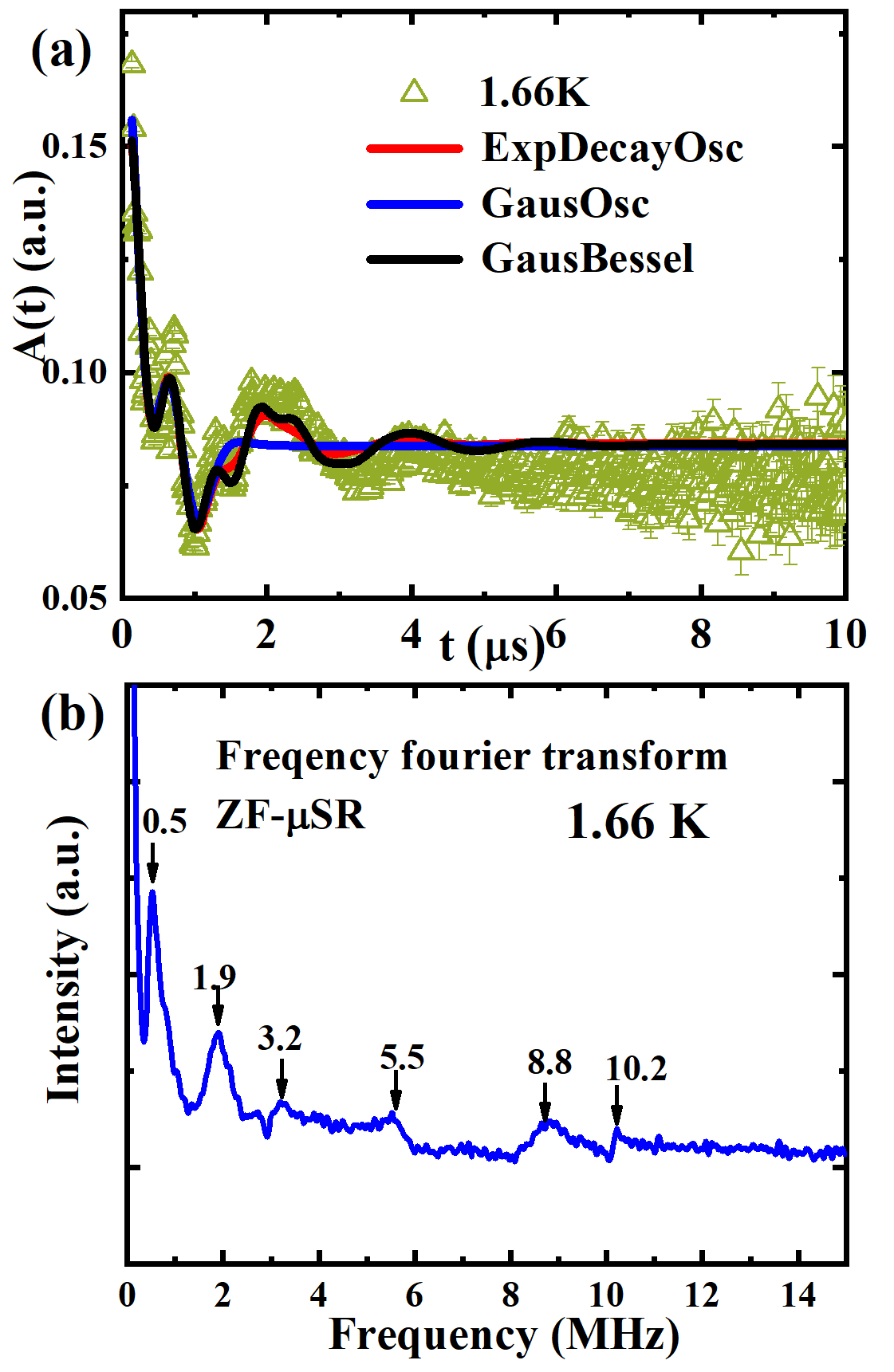}
	\captionsetup{width=0.9\linewidth}
	\caption{(a) Zero-field $\mu$SR asymmetry $A(t)$ of CCCVO measured at $T = 1.66$~K. The experimental data are shown by 	open symbols with error bars. Solid lines represent fits using an exponentially damped oscillatory function (red), a Gaussian-damped oscillatory function (blue), and a Gaussian-damped Bessel function (black).
	(b) Fast Fourier transform (FFT) of the ZF-$\mu$SR asymmetry spectrum measured at $T = 1.66$~K. Several frequency components are visible at approximately 0.5, 1.9, 3.2, 5.5, 8.8, and 10.2~MHz, indicating a broad distribution of internal magnetic fields. The FFT is shown for qualitative visualization of the frequency content and is not used for quantitative fitting due to the limited frequency resolution of the pulsed muon source.}
	\label{c_r3}
\end{figure}

\begin{figure}
	\centering
	\includegraphics[width=1\columnwidth]{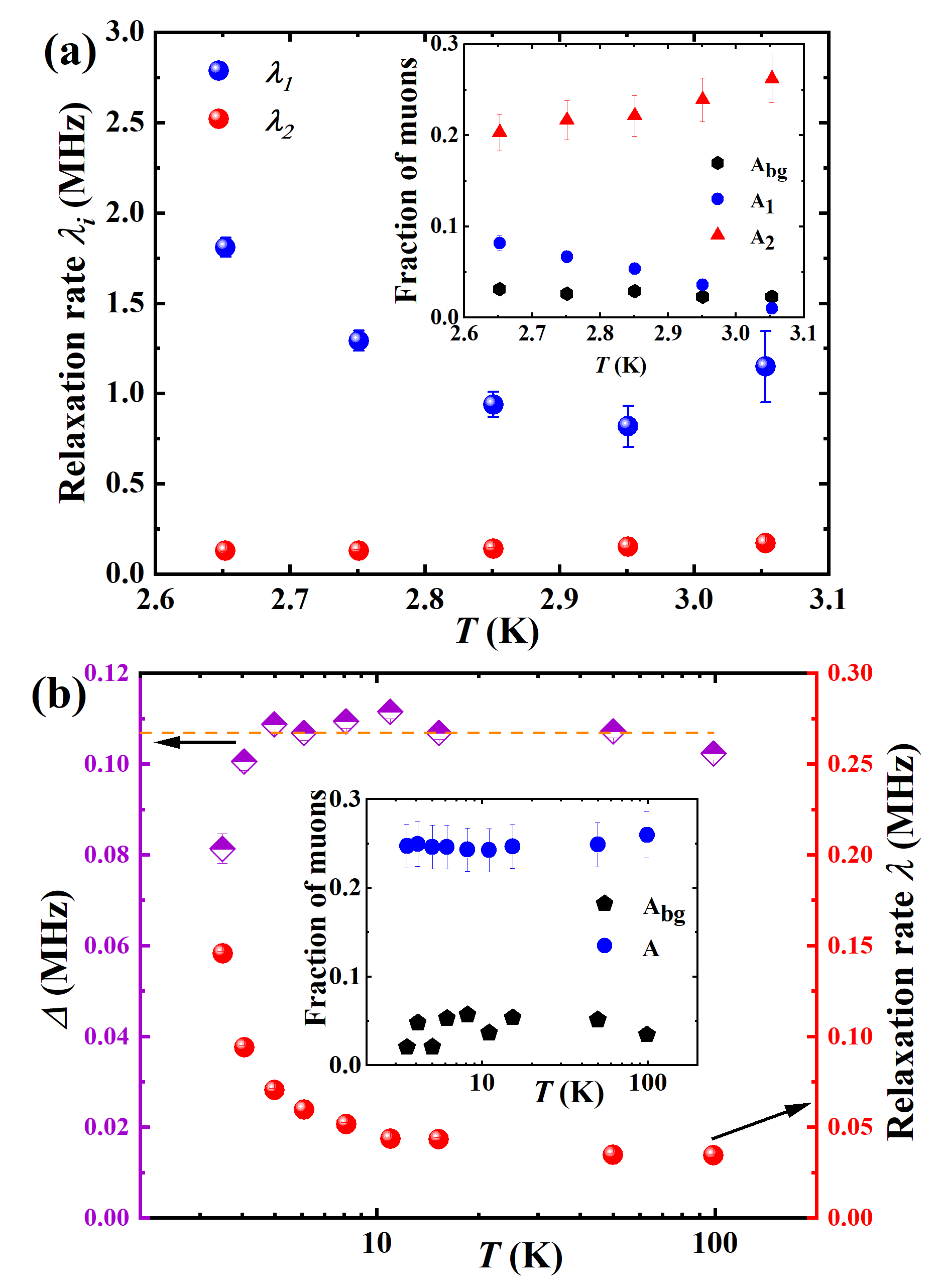}
	\captionsetup{width=0.9\linewidth}
	\caption{(a)Temperature dependence of the relaxation rates obtained from fits to the ZF-$\mu$SR spectra in the critical regime above 2.6~K.The enhancement of the relaxation rates near the transition reflects the slowing down of spin fluctuations. Inset: corresponding asymmetry fractions of the two relaxing components. (b)Temperature dependence of the Kubo--Toyabe field-distribution width $\Delta$ and exponential relaxation rate $\lambda$. The nearly temperature-independent $\Delta$ confirms that the high-temperature relaxation is dominated by nuclear dipolar fields.}
	\label{musr3}
\end{figure}
\section{Muon spin relaxation}

Zero-field (ZF) $\mu$SR measurements were performed at the ISIS Neutron and Muon Source, UK, using a pulsed muon beam. The pulsed nature of the source imposes intrinsic limitations on the accessible frequency window. In particular, high-frequency components above $\sim 10$~MHz cannot be reliably resolved, while low-frequency components are increasingly affected by noise at long times. Consequently, the apparent frequency components extracted below $T \simeq 1.1$~K differ from those observed at higher temperatures, reflecting instrumental limitations rather than intrinsic changes in the magnetic structure. These low-temperature frequencies therefore do not directly correspond to the frequency branches observed at higher temperatures and were excluded from the quantitative analysis.

The oscillatory signal observed below $T_{\mathrm{N}}$ is strongly damped and deviates significantly from a simple single-frequency cosine oscillation, suggesting the presence of multiple frequency components arising from distinct internal magnetic fields at multiple muon stopping sites. To investigate this behavior in detail, the ZF-$\mu$SR spectrum measured at $T = 1.66$~K, recorded with the highest statistical quality (approximately $2.5 \times 10^8$ events), was analyzed using several fitting models, as shown in Fig.~\ref{c_r3}(a).

The presence of multiple frequency components is further illustrated by the fast Fourier transform (FFT) of the ZF-$\mu$SR spectrum measured at 1.66~K [Fig.~\ref{c_r3}(b)]. The FFT reveals several distinct peaks, consistent with a broad distribution of internal magnetic fields arising from multiple muon stopping sites. Owing to the finite time window and limited frequency resolution of the pulsed muon source, the FFT is used here solely for qualitative visualization and not for quantitative analysis.

Fits employing a sum of cosine functions do not provide an adequate description of the data, indicating that the oscillatory signal cannot be captured by a small number of well-defined precession frequencies. This behavior is naturally expected in CCCVO due to the presence of multiple crystallographically inequivalent muon stopping sites associated with distinct O and Cl environments. While, in principle, the data could be modeled using several sinusoidal components corresponding to each inequivalent muon site, such an approach would involve an impractically large number of free parameters.

Instead, the data are well described by a Gaussian-damped Bessel function~\cite{savici2002}, as shown in Fig.~\ref{c_r3}(a). This phenomenological form effectively captures the broad distribution of quasistatic internal magnetic fields at the muon sites. It is important to emphasize that the use of a Bessel function in this context should not be interpreted as definitive evidence for incommensurate magnetic order; rather, it likely reflects the strongly broadened field distribution arising from multiple muon stopping environments.

In the temperature range 2.6--3.05 K, where the oscillatory component disappears upon warming, the ZF-$\mu$SR spectra were described using two exponential relaxation components:
\begin{equation}
	A(t)=A_{\rm bg}+A_1\exp(-\lambda_1 t)+A_2\exp(-\lambda_2 t),
\end{equation}
where $A_{\mathrm{bg}}$ represents the temperature-independent background, and $A_1$ and $A_2$ are the partial asymmetries associated with the relaxation rates $\lambda_1$ and $\lambda_2$, respectively. The temperature dependences of the relaxation rates and corresponding partial asymmetries are shown in Fig.~\ref{musr3}. The enhancement of the relaxation rates near the upper end of the oscillatory regime is consistent with slow magnetic fluctuations and a broad distribution of fluctuation timescales.

At higher temperatures ($T\geq3.5$ K), the ZF-$\mu$SR spectra were fitted using a static Gaussian Kubo--Toyabe function multiplied by an exponential relaxation term:
\begin{equation}
	A(t)=A_0 G_{\rm KT}(t)\exp(-\lambda t),
	\label{c_e4}
\end{equation}
where,
\begin{equation}
	G_{\rm KT}(t)=
	\frac{1}{3}
	+\frac{2}{3}
	\left(1-\Delta^2 t^2\right)
	\exp\left(-\frac{\Delta^2 t^2}{2}\right).
\end{equation}
Here, $\Delta$ characterizes the width of the static local-field distribution, while $\lambda$ accounts for an additional dynamic relaxation channel. Figure Sx(b) shows the temperature dependence of $\Delta$ and $\lambda$. The extracted field-distribution width remains nearly temperature-independent, with $\Delta\simeq0.11$ MHz at high temperatures, corresponding to an internal field of approximately 0.8 mT. This behavior is consistent with relaxation dominated by nuclear dipolar fields, with a weak contribution from residual electronic spin fluctuations.

\bibliography{ref}